\documentclass[10pt,a4paper]{article}

\usepackage[utf8]{inputenc}
\usepackage{amsmath, amssymb, amsthm, amsfonts}
\usepackage{algorithm}
\usepackage{algpseudocode}
\usepackage{geometry}
\usepackage{bm}
\usepackage{graphicx}
\usepackage{enumitem}
\setlist[itemize]{label=$\bullet$}
\usepackage{booktabs}
\usepackage{multirow}
\usepackage[hidelinks]{hyperref}

\newtheorem{theorem}{Theorem}[section]
\newtheorem{lemma}[theorem]{Lemma}
\newtheorem{proposition}[theorem]{Proposition}
\newtheorem{corollary}[theorem]{Corollary}
\newtheorem{assumption}[theorem]{Assumption}
\theoremstyle{definition}
\newtheorem{definition}[theorem]{Definition}
\newtheorem{convention}[theorem]{Convention}
\theoremstyle{remark}
\newtheorem{remark}[theorem]{Remark}

\newcommand{\ten}[1]{\mathcal{#1}}
\newcommand{\mat}[1]{\bm{#1}}
\newcommand{\E}{\mathbb{E}}
\newcommand{\R}{\mathbb{R}}
\newcommand{\Var}{\operatorname{Var}}

\newcommand{\wh}[1]{\widehat{#1}}
\DeclareMathOperator{\dCov}{dCov}
\DeclareMathOperator{\dCor}{dCor}
\DeclareMathOperator{\Cov}{Cov}
\DeclareMathOperator{\erank}{erank}
\DeclareMathOperator{\CKA}{CKA}

\title{\textbf{Response-Guided Screening and Sketching for Regression on\\ CP-Structured Tensor Covariates}}
\author{Aniv Mazumder\\[2pt] \small Indian Statistical Institute, Kolkata}
\date{}

\begin{document}

\maketitle

\begin{abstract}
We study regression of a scalar response on a tensor covariate of ambient dimension $P=\prod_k p_k$ that
is supplied as a rank-$R$ CP decomposition, as in multimodal fusion and polynomial feature expansion. We
develop a response-guided pipeline that works only on the CP factors: it screens modes, CP components and
coordinates, compresses the retained structure with TensorSketch, and fits ridge regression averaged over
randomized repetitions, without forming any $P$-dimensional object. We compare two screening statistics:
multivariate distance correlation, and a cross-covariance energy statistic that extends the
cross-covariance tensor $\E[y\ten X]$ to subsets of modes. In a multilinear model with independent
mean-zero factors, the population energy is positive precisely on the active mode subsets, including
multiplicative signals, for which marginal distance correlation has low power. A permutation-calibrated
component screen removes redundant CP components. We show that spectral-entropy mode ranking can be
computed exactly from the CP factors. For TensorSketch we give a self-contained proof of the bound
$(3^d-1)m^{-1}\|\ten X\|_F^2\|\ten Y\|_F^2$ on the mean squared inner-product error for arbitrary
order-$d$ tensors, and an exact formula for the population loss of regression on averaged sketches, which
does not vanish with the sample size when the sketch is smaller than the retained tensor. In simulations
with observed CP factors, energy screening with component screening attains near-oracle error in most
replicates for single-mode and pairwise multiplicative signals, where distance-correlation screening fails on
the pairwise signal; for a correctly specified linear tensor model, CP tensor regression is more accurate.
\end{abstract}


\section{Introduction}
\label{sec:intro}

\paragraph{Problem.} Let $y\in\R$ be a response and $\ten X\in\R^{p_1\times\cdots\times p_D}$ a tensor
covariate of ambient dimension $P=\prod_{k=1}^D p_k$. Vectorizing $\ten X$ and fitting a linear model is
conceptually simple and computationally hopeless once $P$ is large: both the number of parameters and the
cost of any screening or compression step computed on the vectorized covariate scale with $P$. Low-rank
tensor regression \cite{zhou2013tensor, guhaniyogi2017bayesian} reduces the number of parameters by
imposing a CP structure on the coefficient tensor, and compressed Bayesian tensor regression
\cite{casarin2025compressed} reduces the covariate by random projection, but both still operate
on the dense covariate.

This paper concerns covariates that are \emph{supplied} in factored form,
\begin{equation}
\ten X_i=\sum_{r=1}^R x_i^{(1,r)}\otimes\cdots\otimes x_i^{(D,r)},\qquad x_i^{(k,r)}\in\R^{p_k},
\label{eq:cp-intro}
\end{equation}
so that storing observation $i$ costs $R\sum_k p_k$ numbers instead of $P$. Such covariates arise whenever a
feature space is built from interactions of lower-dimensional objects: bilinear pooling of image and text
features \cite{fukui2016multimodal}, outer-product fusion of language, visual and acoustic embeddings
\cite{zadeh2017tensor}, polynomial feature maps of a single vector \cite{pham2013fast}, and
user--item--context representations in recommender systems. In these settings the $P$-dimensional
covariate never needs to exist, and the question is how to select and compress the response-relevant part
of the factored representation without leaving it. The purpose of this work is to give procedures for this
task whose cost does not depend on $P$, to state what can be proved about them at the population level, and
to show by simulation when they predict well and when they do not.

\paragraph{Example.} In multimodal sentiment analysis each utterance $i$ carries a language embedding
$x_i^{(1)}$, a visual embedding $x_i^{(2)}$ and an acoustic embedding $x_i^{(3)}$, and tensor fusion
\cite{zadeh2017tensor} uses $x_i^{(1)}\otimes x_i^{(2)}\otimes x_i^{(3)}$ as the covariate ($D=3$, $R=1$);
with several speakers or segments per utterance one obtains $R>1$ components, one per entity. With
embeddings of dimension $300$, $P=2.7\times10^7$, while the factors occupy $900R$ numbers. The sentiment
score may depend on the language embedding alone, on an interaction between language and tone of voice, or
on all three modalities, and only some of the $R$ entities may matter. A useful procedure should discover
which modes, which components and which coordinates carry the signal, and fit a predictor on them, using
only the factors.

\paragraph{Where the methods apply.} Publicly available data of two kinds fit this framework.
\begin{itemize}[leftmargin=*]
\item \emph{Natively CP-structured covariates}, to which the pipeline of Section~\ref{sec:pipeline} applies
directly. In the MovieLens data \cite{harper2015movielens} each rating is an interaction of a user, a movie
and a context (genre or time), and indicator or embedding vectors for the three give one rank-one covariate
per rating; the 25M release has about $1.6\times10^5$ users and $6\times10^4$ movies, so the explicit
tensor cannot be formed. The NYC taxi trip records \cite{nyctlc} index each trip by pickup zone, dropoff
zone and hour of day, with fare or duration as the response, and the Instacart orders
\cite{instacart2017} give user--product--time interactions of the same form. In the PAMAP2 wearable-sensor
data \cite{reiss2012introducing}, windowed inertial measurements at the wrist, chest and ankle can be combined into
an order-three outer product, the sensor analogue of the multimodal example above, with heart rate as a
continuous response.
\item \emph{Densely observed multi-way covariates}, to which SEMR (Section~\ref{sec:semr}) applies directly
and the pipeline applies after the factors are estimated. Examples are region-by-region connectivity
matrices from the ABIDE \cite{dimartino2014autism} and ADHD-200 \cite{bellec2017neuro} resting-state fMRI
collections, with age or a symptom score as the response; gene-by-tissue expression slices from GTEx
\cite{gtex2020atlas}, with a donor attribute as the response (the public files give age in
ten-year brackets); and wave-by-domain panels of
summary scores from Add Health \cite{harris2019cohort}, with a later-wave outcome as the response. Here the
modes have different origins (genes versus tissues, waves versus measured domains), so their covariances
differ, which is the situation the precision weighting of SEMR is designed for.
\end{itemize}
In all of these the response may depend on only some modes, some coordinates or some components, which is
what the screening stages are for. The present paper evaluates the methods by simulation only; applying
them to these datasets is planned (Section~\ref{sec:discussion}).

\paragraph{Models.} We do not assume a general regression function $y=f(\ten X)+\varepsilon$. The paper
works with two explicit models (Section~\ref{sec:models}). The \emph{linear tensor model}
$y=\langle\ten B,\ten X\rangle+\varepsilon$ is linear in the full covariate. The
\emph{component-sparse multilinear model}
\[
y=\sum_{r\in S}\Big\langle \ten W_r,\ \bigotimes_{k\in A} x^{(k,r)}\Big\rangle+\varepsilon,
\qquad S\subseteq[R],\ A\subseteq[D],
\]
lets the response depend on a subset $S$ of components and, within them, on a subset $A$ of modes. It
contains the linear tensor model ($A=[D]$, $S=[R]$, $\ten W_r=\ten B$), linear models in a single factor
($|A|=1$), and multiplicative interactions between factors ($|A|\ge2$); sums of such terms over different
mode subsets are also covered. It is nonlinear in the factors but linear in the product features
$\bigotimes_{k\in A}x^{(k,r)}$, and every predictor in this paper is linear in such product features.
Signals that are nonlinear within a mode, such as $y=\langle a,x^{(1)}\rangle^2+\varepsilon$, lie outside
both models; we include one such design in the simulations to show the resulting failure.

\paragraph{Method in a nutshell.} The main procedure (Section~\ref{sec:pipeline}, Algorithm~\ref{alg:pipeline})
has five stages, all computed from the factors:
(1) score every mode, or every small subset of modes, by its dependence with $y$;
(2) select a few modes, and screen out CP components that carry no signal by a permutation test;
(3) within each selected mode, select a few coordinates;
(4) compress the retained CP tensor, a product over the selected modes restricted to the selected
coordinates, with TensorSketch, which never forms that product explicitly;
(5) fit ridge regression on the sketched features, and average predictions over $B$ repetitions of
stages 2--5 with fresh random selections and hash functions. For the scores in stages 1--3 we compare
multivariate distance correlation with a cross-covariance energy statistic introduced here.

Two quantities drive these procedures. The first is the cross-covariance tensor
$\ten C_{xy}=\E[y\ten X]$, the negative gradient of the squared risk at the zero coefficient and the
starting point of marginal screening \cite{fan2008sure}. The second is distance correlation
\cite{szekely2007measuring}, which detects arbitrary dependence between $y$ and a mode-$k$ factor and was
used for grouped screening by \cite{li2012feature}. Both are marginal in an important sense, and the
simulations of Section~\ref{sec:simulations} show that the choice between them, and the level at which
they are applied, determine whether a screening-and-sketching procedure predicts well.

\paragraph{Contributions.} The individual tools are established: distance correlation and its independence
characterization \cite{szekely2007measuring}, grouped distance-correlation screening \cite{li2012feature},
fast univariate distance correlation \cite{huoszekely2016fast}, successive sampling \cite{tille2006sampling},
TensorSketch \cite{pham2013fast}, centred kernel alignment \cite{cortes2012algorithms} and effective rank
\cite{roy2007effective}. The contributions are the following.
\begin{enumerate}[leftmargin=*]
\item A screening-and-sketching pipeline for CP-structured covariates (Section~\ref{sec:pipeline}) that
selects modes, CP components and coordinates, and compresses the retained structure with TensorSketch
without materializing the selected $\prod_{k\in\mathcal K}p_k'$-dimensional tensor. Its mode-level screening
cost is $O(Rn^2\sum_k p_k)$ instead of $O(n^2P)$.
\item A cross-covariance energy statistic (Section~\ref{sec:cce}), a diagonal-deleted centred-kernel-alignment
score between $y$ and a product of per-mode Gram matrices, that extends $\ten C_{xy}$ from the full mode
set to arbitrary mode subsets. Proposition~\ref{prop:subset-id} shows that, for independent mean-zero
factors and under nondegeneracy conditions, its population value is positive precisely on the active mode
subsets, including those carrying a multiplicative signal; a single-mode marginal statistic can only detect
such signals through features of the conditional distribution other than its mean.
\item A component-screening stage (Section~\ref{sec:stage-comp}) that addresses redundant CP rank. When
$R$ exceeds the number of response-relevant components, every redundant component enters the sketch as
noise; we score components with the same energy statistic, calibrate a threshold by a max-permutation
null, and prove that non-signal components have zero population score (Proposition~\ref{prop:comp}).
\item For spectral-entropy mode ranking (SEMR) of a precision-weighted proxy for $\ten C_{xy}$
(Section~\ref{sec:semr}): an exact evaluation from the supplied CP factors without constructing the $P$-dimensional tensor
(Proposition~\ref{prop:cp-gram}), and a mode-wise sparsified evaluation for dense covariates that removes
the $\sum_k p_k$ multiplier from the $O(nP\sum_kp_k)$ dense cost and preserves the population spectra under
a support condition (Proposition~\ref{prop:sparse-semr}).
\item A self-contained proof of the TensorSketch second-moment bound for two arbitrary order-$d$ tensors
(Theorem~\ref{thm:variance}); the constant $(3^d-1)/m$ is the one obtained by \cite{pham2025tensorsketch}
for tensor powers $x^{\otimes d}$, and the theorem extends it to tensors that need not be symmetric or
rank-one, such as the sums of rank-one terms sketched here. We add a corollary that the sketch retains a
nonzero cross-covariance with probability at least $m/(m+3^{d}-1)$, and an exact formula for the
population excess risk of regression on averaged sketches (Proposition~\ref{prop:representation}), which
shows that projecting below the retained dimension loses a fraction of the signal that does not vanish
with $n$.
\item A simulation study (Section~\ref{sec:simulations}) with explicitly specified data-generating
processes, including comparisons with ridge and lasso on the vectorized covariate, DC-SIS, CP tensor
regression and mode-wise random projection, an ablation of each stage, an experiment on compression
below the retained dimension, and experiments isolating rank redundancy, interaction signals, nonlinear
signals and noisy factors.
\end{enumerate}
Throughout, the CP factors are treated as observed (Assumption~\ref{ass:oracle}). How estimation of the
factors from dense tensors affects screening and prediction is not studied here.

\paragraph{Organization.} Section~\ref{sec:related-work} reviews related work. Section~\ref{sec:setup}
fixes notation, models and dependence measures. Section~\ref{sec:sketch} states the TensorSketch results.
Section~\ref{sec:crosscov} develops the cross-covariance statistics: SEMR and its $P$-free and sparse
evaluations, and the cross-covariance energy statistic. Section~\ref{sec:pipeline} specifies the pipeline
and its cost. Section~\ref{sec:simulations} reports simulations and Section~\ref{sec:discussion}
discusses limitations. Proofs are collected in the Appendix.

\section{Related Work}
\label{sec:related-work}

\paragraph{Marginal and interaction screening.} Sure independence screening ranks predictors by marginal
correlation with the response \cite{fan2008sure}. DC-SIS \cite{li2012feature} replaces correlation with
distance correlation \cite{szekely2007measuring}, extends the sure-screening property beyond linear
models, and applies directly to grouped predictors by computing one multivariate score per group. Our
mode-level score (Eq.~\eqref{eq:rho}) is this grouped DC-SIS score with a CP factor as the group, and our
coordinate-level score is the univariate DC-SIS score. Marginal screening is known to miss predictors that
act only through interactions; dedicated interaction screening procedures include \cite{hao2014interaction}
and distance-correlation-based interaction pursuit \cite{kong2017interaction}. Our cross-covariance energy
statistic addresses the same issue for the specific structure of CP-factored covariates, where an
interaction between modes is a product of factor projections and can be scored without forming pairwise
feature products. Kernel dependence measures based on the Hilbert--Schmidt independence criterion
\cite{gretton2005measuring}, including its unbiased form used for feature selection \cite{song2012feature}
and centred kernel alignment \cite{cortes2012algorithms, kornblith2019similarity}, underlie that statistic.
Two closer antecedents should be noted. Kernel machine regression with the Hadamard product of two Gram
matrices as an interaction kernel was used to test interactions between two multidimensional variable sets
by \cite{ge2015kernel}. For two modes, a centred response and mean-zero factors, the population energy
$\|\E[y\,x^{(1)}\otimes x^{(2)}]\|_F^2$ is the squared norm of the third-order joint cumulant of
$(y,x^{(1)},x^{(2)})$, which is the linear-kernel case of the Lancaster interaction measure behind the
kernel test for three-variable interactions of \cite{sejdinovic2013kernel}. Our statistic keeps linear
kernels, so that population values are cross-covariance energies, and uses them to rank and screen many
mode subsets and CP components of a factored covariate, rather than to test a single interaction.

\paragraph{Tensor regression and compression.} CP tensor regression \cite{zhou2013tensor} estimates a
low-rank coefficient tensor by block relaxation; Bayesian tensor regression \cite{guhaniyogi2017bayesian}
places a low-rank prior with multiway shrinkage on it. Compressed Bayesian tensor regression
\cite{casarin2025compressed} compresses the covariate with mode-wise generalized random projections before
fitting a low-rank Bayesian model, and CoMET \cite{sarkar2026comet} uses mode-wise projections in a
mixed-effects setting; tensorized random projections \cite{rakhshan2020tensorized} are a related
construction. These projections do not depend on the response. Targeted random projection
\cite{mukhopadhyay2020targeted} biases a projection towards response-relevant directions for vector
covariates. SEMR (Section~\ref{sec:semr}) allocates mode-wise projection dimensions using the spectrum of a
response-dependent proxy tensor, and the pipeline of Section~\ref{sec:pipeline} discards modes,
components and coordinates before compression. Random-projection ensembles \cite{cannings2017random} and
sparse random projections \cite{li2006very, bingham2001random} are complementary.

\paragraph{Sketching.} CountSketch \cite{charikar2002finding} and TensorSketch \cite{pham2013fast} give
unbiased inner-product estimates for vectors and tensor products. The variance of TensorSketch was stated
under a simplifying assumption in \cite{pham2013fast}; rigorous bounds for the polynomial-kernel case are
given by \cite{avron2014subspace}, the authors' extended version \cite{pham2025tensorsketch} corrects the
original bound and proves $\Var\le(3^d-1)m^{-1}\|x\|^{2d}\|y\|^{2d}$ for the sketches of tensor powers
$x^{\otimes d}$ and $y^{\otimes d}$ \cite[Theorem~9]{pham2025tensorsketch}, and \cite{ahle2020oblivious}
develops sketches whose dimension is polynomial rather than exponential in the tensor order.
Theorem~\ref{thm:variance} extends the bound of \cite{pham2025tensorsketch}, with the same constant, to two
arbitrary, not necessarily symmetric or rank-one, order-$d$ tensors, which is the case needed for sums of
CP components with different factors. Higher-order count sketch \cite{shi2019higher}
is an alternative construction. General background is in \cite{woodruff2014sketching}.

\paragraph{Sampling and ensembling.} Successive sampling without replacement with renormalized weights is
a standard design \cite{tille2006sampling}; fixed-inclusion-probability designs \cite{sampford1967sampling}
solve a different problem (Remark~\ref{rem:not-inclusion}). Averaging over randomized selections and hash
functions while keeping the training sample fixed differs from bagging \cite{breiman1996bagging}, which
resamples observations.

\section{Setup, Models and Dependence Measures}
\label{sec:setup}

\subsection{Notation and observed CP factors}
We observe $\{(y_i,\ten X_i)\}_{i=1}^n$ with $y_i\in\R$ and $\ten X_i\in\R^{p_1\times\cdots\times p_D}$,
$P=\prod_{k=1}^D p_k$. The symbol $p_k$ always denotes the dimension of mode $k$. For a tensor $\ten T$,
$T_{(k)}$ is its mode-$k$ unfolding, $\ten T\times_k M$ its mode-$k$ product with a matrix $M$
\cite{kolda2009tensor}, and $\|\ten T\|_F$ its Frobenius norm. For a vector $x$ and an index set $J$,
$x[J]$ is the subvector indexed by $J$. The Hadamard product of matrices is $\circ$.

\begin{assumption}[Observed CP factors]
\label{ass:oracle}
Each covariate is supplied as a rank-$R$ CP decomposition
\begin{equation}
\ten X_i=\sum_{r=1}^R \ten X_i^{(r)},\qquad
\ten X_i^{(r)}=x_i^{(1,r)}\otimes\cdots\otimes x_i^{(D,r)},\qquad x_i^{(k,r)}\in\R^{p_k},
\label{eq:cp}
\end{equation}
with components aligned across observations, so that for each $(k,r)$ the matrix
$\mat X^{(k,r)}\in\R^{n\times p_k}$ with rows $(x_i^{(k,r)})^\top$ is well defined.
\end{assumption}

When factors must be estimated from dense tensors, $R$ must be chosen, the fit is approximate, and CP
components are identified only up to permutation and scaling, so an alignment across observations is
needed before $\mat X^{(k,r)}$ can be formed. These issues are outside the present analysis
(Section~\ref{sec:discussion}). In particular, if $\ten X_i$ is approximated by a fitted decomposition
$\wh{\ten X}_i$ of rank $\wh R$, then $\wh R$ need not equal the rank of any exact decomposition of
$\ten X_i$, and the factors of $\wh{\ten X}_i$ need not coincide with the factors that enter the
response; Assumption~\ref{ass:oracle} removes both issues by taking the factors, and their number $R$, as
given. The rank $R$ is not assumed minimal: some components may be unrelated to the response, which is the
situation addressed in Section~\ref{sec:stage-comp}.

\subsection{Regression models}
\label{sec:models}
Two models are used. The \emph{linear tensor model} is
\begin{equation}
y_i=\langle\ten B,\ten X_i\rangle+\varepsilon_i,
\label{eq:model-linear}
\end{equation}
with coefficient tensor $\ten B$ and noise $\varepsilon_i$ independent of $\ten X_i$ with mean zero and
variance $\sigma^2$. Under \eqref{eq:cp}, every component contributes $\langle\ten B,\ten X_i^{(r)}\rangle$
with the same $\ten B$.

The \emph{component-sparse multilinear model} lets the response depend on a subset $S\subseteq[R]$ of
components and, within each, on a subset $A\subseteq[D]$ of modes:
\begin{equation}
y_i=\sum_{r\in S}\Big\langle \ten W_r,\ \bigotimes_{k\in A} x_i^{(k,r)}\Big\rangle+\varepsilon_i,
\qquad \ten W_r\in\R^{\times_{k\in A}p_k}.
\label{eq:model-comp}
\end{equation}
Model \eqref{eq:model-linear} is the case $A=[D]$, $S=[R]$, $\ten W_r=\ten B$. Model
\eqref{eq:model-comp} with $|A|=1$ is a linear model in one factor; with $|A|\ge2$ it is a multiplicative
interaction between modes. If $R$ is larger than the number of response-relevant components, $S$ is a
proper subset of $[R]$. Sums of terms of the form \eqref{eq:model-comp} over different mode subsets are also
considered (Remark~\ref{rem:augment}). The factor-level model is natural when the components are
themselves meaningful, for example one component per entity in a multi-entity fusion; when components are
exchangeable parts of a tensor, \eqref{eq:model-linear} is the natural model.

\begin{convention}[Screening-only standardization]
\label{conv:standardize}
Screening statistics are computed on standardized factors $\check x_i^{(k,r)}$, obtained by centring and
scaling each coordinate with training-set moments; the same transformation is applied to held-out data.
Compression and regression use the original factors $x_i^{(k,r)}$. Constant coordinates receive score zero.
\end{convention}

\subsection{Distance correlation}
\label{sec:dcor}
\paragraph{Population version.} For random vectors $U\in\R^p$ and $V\in\R^q$ with
$\E\|U\|+\E\|V\|<\infty$, joint characteristic function $\phi_{U,V}$ and marginal characteristic functions
$\phi_U,\phi_V$, the population distance covariance \cite{szekely2007measuring} is
\begin{equation}
\dCov^2(U,V)=\frac1{c_pc_q}\int_{\R^{p+q}}\frac{|\phi_{U,V}(t,s)-\phi_U(t)\phi_V(s)|^2}{\|t\|^{1+p}\|s\|^{1+q}}\,dt\,ds,
\qquad c_d=\frac{\pi^{(1+d)/2}}{\Gamma\big((1+d)/2\big)},
\label{eq:dcov-pop}
\end{equation}
and, with $(U',V')$ and $(U'',V'')$ independent copies of $(U,V)$, it equals
$\E\|U-U'\|\|V-V'\|+\E\|U-U'\|\,\E\|V-V'\|-2\,\E\|U-U'\|\|V-V''\|$. The population distance correlation is
$\dCor^2(U,V)=\dCov^2(U,V)/\sqrt{\dCov^2(U,U)\dCov^2(V,V)}$ when the denominator is positive, and $0$
otherwise.

\begin{remark}[Independence characterization]
\label{rem:dcor-indep}
Since the weight in \eqref{eq:dcov-pop} is positive, $\dCov^2(U,V)=0$ if and only if
$\phi_{U,V}=\phi_U\phi_V$, that is, if and only if $U$ and $V$ are independent; equivalently $\dCor(U,V)=0$
if and only if $U$ and $V$ are independent \cite[Theorem~3]{szekely2007measuring}. This is a population
statement and is used here only as motivation: it is the reason distance correlation, unlike a linear
score, can in principle detect a nonlinear dependence between $y$ and a mode-$k$ factor.
\end{remark}

\paragraph{Sample version.} For samples $u_1,\ldots,u_n\in\R^p$ and $v_1,\ldots,v_n\in\R^q$ let
$a_{ij}=\|u_i-u_j\|$, $b_{ij}=\|v_i-v_j\|$, and let $A_{ij}$, $B_{ij}$ be their double-centred versions. The
sample distance covariance and correlation \cite{szekely2007measuring} are
\begin{equation}
\wh{\dCov}^2(u,v)=\frac1{n^2}\sum_{i,j}A_{ij}B_{ij},\qquad
\wh{\dCor}^2(u,v)=\frac{\wh{\dCov}^2(u,v)}{\sqrt{\wh{\dCov}^2(u,u)\,\wh{\dCov}^2(v,v)}}\in[0,1],
\label{eq:dcor}
\end{equation}
with $\wh{\dCor}(u,v):=0$ if either distance variance is zero.

\paragraph{Consistency and rates.} Under finite first moments the sample distance covariance converges
almost surely to \eqref{eq:dcov-pop} \cite[Theorem~2]{szekely2007measuring}. Rates are also available. If
$U$ and $V$ are independent, $n\,\wh{\dCov}^2(u,v)$ converges in distribution
\cite[Theorem~5]{szekely2007measuring}, so $\wh{\dCov}^2(u,v)=O_P(n^{-1})$ under independence. For screening
many predictors, \cite[Theorem~1]{li2012feature} show that if the predictors and the response have
sub-exponential tails uniformly (their condition (C1)), then for any $0<\kappa<1/2$ and
$0<\gamma<1/2-\kappa$ the sample squared distance correlations $\wh\omega_j$ of $p$ predictors, which may
be vector-valued groups, satisfy
\begin{equation}
\Pr\Big(\max_{1\le j\le p}|\wh\omega_j-\omega_j|\ge c\,n^{-\kappa}\Big)
\le O\Big(p\big[\exp\{-c_1n^{1-2(\kappa+\gamma)}\}+n\exp(-c_2n^{\gamma})\big]\Big)
\label{eq:dcsis-rate}
\end{equation}
for constants $c,c_1,c_2>0$, where $\omega_j$ is the population squared distance correlation. Applied to
the $DR$ mode-level scores, and ignoring the estimation of the standardization in
Convention~\ref{conv:standardize}, \eqref{eq:dcsis-rate} shows that the sample scores are uniformly within
$cn^{-\kappa}$ of their population values with probability tending to one when
$\log(DR)=o(n^{\min\{\gamma,\,1-2(\kappa+\gamma)\}})$, provided condition (C1) holds; it can fail for
products of Gaussian factors, whose squares do not have finite exponential moments.
A uniform deviation bound of this kind is one ingredient of selection consistency, which would additionally
require a gap between the population scores of active and inactive modes. For multiplicative signals the
dependence between $y$ and each active factor acts only through the conditional variance
(Proposition~\ref{prop:subset-id}(c)), so this gap can be small, and no selection-consistency result is
claimed here.

Computing \eqref{eq:dcor} costs $O(n^2(p+q))$ time and $O(n^2)$ memory. When $p=q=1$ the algorithm of
\cite{huoszekely2016fast} computes it in $O(n\log n)$ time and $O(n)$ memory. The $y$-side double-centred
matrix is formed once and reused across all evaluations.

\subsection{Diagonal-deleted centred kernel alignment}
\label{sec:cka}
Let $\tilde y=y-\bar y\mathbf 1$ and let $K\in\R^{n\times n}$ be a Gram matrix. Write $H=I-n^{-1}\mathbf
1\mathbf 1^\top$ and let $K_0$ be $HKH$ with its diagonal set to zero. We use
\begin{equation}
\CKA_0(y,K)=\frac{\tilde y^\top K_0\,\tilde y}{\|\tilde y\|^2\,\|K_0\|_F}.
\label{eq:cka}
\end{equation}
With $K$ the linear Gram matrix of feature vectors $z_i$, the numerator is
$\sum_{i\neq i'}\tilde y_i\tilde y_{i'}\langle z_i-\bar z,z_{i'}-\bar z\rangle$, an estimate of
$n^2\|\E[(y-\E y)(z-\E z)]\|^2$ from which the positive diagonal terms $\tilde y_i^2\|z_i-\bar z\|^2$ have
been removed; this removal keeps the null expectation close to zero when the feature dimension is large.
It is motivated by the diagonal deletion in the unbiased HSIC estimator of \cite{song2012feature}, but it is
not that estimator, which contains further correction terms; we use \eqref{eq:cka} only as a ranking score. Equation~\eqref{eq:cka} is centred kernel alignment
\cite{cortes2012algorithms} between $K$ and the rank-one response kernel $\tilde y\tilde y^\top$, computed
with a zero-diagonal kernel. It can be negative; negative values are treated as zero when converted to
selection weights. If $\|\tilde y\|=0$ or $\|K_0\|_F=0$ we set $\CKA_0(y,K)=0$.

\section{TensorSketch for CP-Structured Tensors}
\label{sec:sketch}

\subsection{Construction}
For each mode $k$ of an order-$d$ tensor space draw an index hash $h_k:[p_k]\to\{0,\ldots,m-1\}$ and a
sign hash $s_k:[p_k]\to\{-1,+1\}$. The mode-$k$ CountSketch \cite{charikar2002finding} of $x\in\R^{p_k}$ is
$\Phi_k(x)_j=\sum_{i:h_k(i)=j}s_k(i)x_i$. For a multi-index $I=(i_1,\ldots,i_d)$ set
$H(I)=\sum_k h_k(i_k)\bmod m$ and $S(I)=\prod_k s_k(i_k)$, and define the TensorSketch of
$\ten T\in\R^{p_1\times\cdots\times p_d}$ by $\Phi(\ten T)_j=\sum_{I:H(I)=j}S(I)\ten T_I$. The following
facts are due to \cite{pham2013fast}.

\begin{proposition}[\cite{pham2013fast}]
\label{prop:ts-conv}
For a rank-one tensor, $\Phi(x^{(1)}\otimes\cdots\otimes x^{(d)})=\Phi_1(x^{(1)})\circledast\cdots\circledast
\Phi_d(x^{(d)})$, where $\circledast$ is circular convolution in $\R^m$. Consequently, for
$\ten T=\sum_{r=1}^R\bigotimes_k x^{(k,r)}$,
\begin{equation}
\Phi(\ten T)=\sum_{r=1}^R\mathcal F^{-1}\Big(\bigodot_{k=1}^d\mathcal F\big(\Phi_k(x^{(k,r)})\big)\Big),
\label{eq:sketch}
\end{equation}
with $\mathcal F$ the discrete Fourier transform, computable in $O(R\sum_kp_k+Rd\,m\log m)$ time without
forming $\ten T$.
\end{proposition}

The proof represents $\Phi_k(x)$ as the polynomial $\sum_i s_k(i)x_it^{h_k(i)}$ in $\R[t]/(t^m-1)$; the
product of these polynomials has coefficient of $t^j$ equal to $\Phi(\ten T)_j$, and multiplication in
$\R[t]/(t^m-1)$ is circular convolution, which the discrete Fourier transform diagonalizes
\cite{oppenheim1999discrete, cooley1965algorithm}.

\begin{assumption}[Hash families]
\label{ass:hash}
The $2d$ functions $h_1,s_1,\ldots,h_d,s_d$ are mutually independent; each $h_k$ is 2-wise independent and
uniform on $\{0,\ldots,m-1\}$; each $s_k$ is 4-wise independent and uniform on $\{-1,+1\}$.
\end{assumption}

The reference implementation uses fully random hash tables. Other 2-wise and 4-wise independent
constructions, such as polynomial hash families in the universal-hashing framework of
\cite{carterwegman1979universal}, can be substituted when explicit tables are undesirable; the proofs require
exactly the independence stated in Assumption~\ref{ass:hash}. See
Appendix~\ref{app:hash}.

\subsection{Moments}
\begin{theorem}[Unbiasedness]
\label{thm:unbiased-tensor}
Under Assumption~\ref{ass:hash}, $\E\langle\Phi(\ten X),\Phi(\ten Y)\rangle=\langle\ten X,\ten Y\rangle$
for all $\ten X,\ten Y\in\R^{p_1\times\cdots\times p_d}$. Only 2-wise independence of the $s_k$ is needed for this theorem; Theorem~\ref{thm:variance} below additionally uses 4-wise independence.
\end{theorem}

\begin{theorem}[Second moment]
\label{thm:variance}
Under Assumption~\ref{ass:hash}, including 4-wise independence of the $s_k$, for all $\ten X,\ten Y\in\R^{p_1\times\cdots\times p_d}$,
\begin{equation}
\E\Big(\langle\Phi(\ten X),\Phi(\ten Y)\rangle-\langle\ten X,\ten Y\rangle\Big)^2
\le\frac{3^d-1}{m}\,\|\ten X\|_F^2\,\|\ten Y\|_F^2 .
\label{eq:variance-bound}
\end{equation}
\end{theorem}

Both proofs are in Appendix~\ref{app:proofs-sketch}. The proof of Theorem~\ref{thm:variance} classifies the
non-vanishing sign moments by a pairing pattern in $\{A,B,C\}^d$, bounds each pattern's contribution by
$\|\ten X\|_F^2\|\ten Y\|_F^2/m$ with a two-step Cauchy--Schwarz argument, and excludes the one pattern that
forces $I=K$. For $d=1$ it gives the familiar CountSketch bound $2m^{-1}\|x\|^2\|y\|^2$. For tensor powers,
$\ten X=x^{\otimes d}$ and $\ten Y=y^{\otimes d}$, the right-hand side of \eqref{eq:variance-bound} is
$(3^d-1)m^{-1}\|x\|^{2d}\|y\|^{2d}$, which is the bound of \cite[Theorem~9]{pham2025tensorsketch} for the
polynomial kernel; Theorem~\ref{thm:variance} shows that the same constant holds for arbitrary tensors,
including the sums of rank-one terms with different factors in each mode that arise in
\eqref{eq:sketch}. For $d=1$ the constant is attained asymptotically by flat vectors; for $d\ge2$,
Table~\ref{tab:validation} shows empirical variances well below the bound for the tensors used there. By Chebyshev's inequality,
\begin{equation}
\Pr\Big(|\langle\Phi(\ten X),\Phi(\ten Y)\rangle-\langle\ten X,\ten Y\rangle|>\epsilon\|\ten X\|_F\|\ten
Y\|_F\Big)\le\frac{3^d-1}{m\epsilon^2}.
\label{eq:m-bound}
\end{equation}

\begin{corollary}[The sketch retains a nonzero cross-covariance]
\label{cor:retain}
Let $\ten V\neq0$ be a fixed tensor and $\Phi$ independent of the data. Then
$\Pr_\Phi\big(\Phi(\ten V)\neq0\big)\ge m/(m+3^d-1)$. In particular, if $\ten V=\E[y\,\ten T]$ is the
cross-covariance of the response with a centred tensor feature $\ten T$, then
$\E[y\,\Phi(\ten T)\mid\Phi]=\Phi(\ten V)$ is nonzero with at least this probability.
\end{corollary}

\begin{proof}
Let $Z=\|\Phi(\ten V)\|^2$. By Theorem~\ref{thm:unbiased-tensor}, $\E Z=\|\ten V\|_F^2$; by
Theorem~\ref{thm:variance} with $\ten X=\ten Y=\ten V$, $\E Z^2\le(1+(3^d-1)/m)\|\ten V\|_F^4$. The
Paley--Zygmund inequality gives $\Pr(Z>0)\ge(\E Z)^2/\E Z^2$. Linearity of $\Phi$ gives the second claim.
\end{proof}

\begin{remark}[Dependence on the order]
\label{rem:order}
Equation~\eqref{eq:m-bound} requires $m\gtrsim3^d/\epsilon^2$ for relative error $\epsilon$. In the pipeline
of Section~\ref{sec:pipeline} the relevant order is the number $d'$ of \emph{selected} modes, not $D$, and
in the simulations $d'\le3$. For large orders, sketches with dimension polynomial in $d$
\cite{ahle2020oblivious} are preferable.
\end{remark}

\subsection{Regression on a sketch}
\label{sec:representation}
Inner-product preservation does not imply that regression on sketched features loses nothing. The next
result quantifies the loss for the averaged predictor used in Stage~5 at the population level, isolating
the effect of the sketch from estimation error. Let $\tilde{\mathbf x}\in\R^{P'}$ be a vectorized tensor
with $\E\tilde{\mathbf x}=0$ and $\Cov(\tilde{\mathbf x})=\sigma_x^2I_{P'}$, let
$y=\langle b,\tilde{\mathbf x}\rangle+\varepsilon$ with $\varepsilon$ independent, mean zero, and let
$\Phi_1,\ldots,\Phi_B$ be independent sketches satisfying Assumption~\ref{ass:hash}. For each $b'$ let
$w_{b'}$ be the population least-squares coefficient of $y$ on $\Phi_{b'}\tilde{\mathbf x}$, write the
resulting predictor as $\langle\beta_{b'},\tilde{\mathbf x}\rangle$ with $\beta_{b'}=\Phi_{b'}^\top w_{b'}$, and
let $\bar\beta=B^{-1}\sum_{b'}\beta_{b'}$. For a coordinate $I$ let $c(I)$ be the number of coordinates
hashed to the same bucket as $I$ (including $I$), and $\kappa_I=\E[1/c(I)]$.

\begin{proposition}[Representation loss]
\label{prop:representation}
The excess risk of the averaged predictor satisfies
\begin{equation}
\E_\Phi\,\E\big(\langle b-\bar\beta,\tilde{\mathbf x}\rangle\big)^2
=\sigma_x^2\sum_{I}b_I^2\Big[(1-\kappa_I)^2+\frac{\kappa_I(1-\kappa_I)}{B}\Big],
\label{eq:representation}
\end{equation}
and $\kappa_I\ge m/(m+P'-1)$ for every $I$. If the $P'$ coordinates are assigned to buckets independently
and uniformly, as by a CountSketch of the vectorized tensor with a fully random hash, then
$\kappa_I=\kappa_{\mathrm{bin}}(m,P')=\frac{m}{P'}\big(1-(1-\tfrac1m)^{P'}\big)$ for all $I$.
\end{proposition}

The proof is in Appendix~\ref{app:proofs-sketch}. Two consequences matter for the pipeline. First, when
$m\ll P'$, $\kappa_I\approx m/P'$ and the excess risk is close to $\sigma_x^2\|b\|^2(1-m/P')^2$ however large
$n$ and $B$ are: regression on a sketch that is much smaller than the retained tensor discards most of the
signal, whether the signal is sparse or dense within the retained block. Second, when $m\gg P'$ the loss
vanishes, but then explicit product features, of dimension $P'$, are equally cheap to fit. The accuracy
of the pipeline therefore comes from screening, which makes $P'$ small; the sketch is a way of computing
features without materializing the retained tensor, with a loss quantified by
\eqref{eq:representation} when $m<P'$. Table~\ref{tab:compression} compares \eqref{eq:representation}
with simulation.

For TensorSketch the composite bucket $H(I)=\sum_kh_k(i_k)\bmod m$ is not assigned independently across
multi-indices when $d'>1$, even with fully random per-mode tables, so $c(I)-1$ is not binomial in general and
$\kappa_{\mathrm{bin}}$ is only an independent-occupancy approximation. For example, with $d'=2$,
$p_1'=p_2'=2$ and $m=2$, $c(I)=2$ with probability $3/4$ and $c(I)=4$ with probability $1/4$, so
$\kappa_I=7/16$, whereas $\kappa_{\mathrm{bin}}(2,4)=15/32$. Equation \eqref{eq:representation} holds with
the exact $\kappa_I$ in all cases, and $\kappa_I$ is easily computed by Monte Carlo over the per-mode hashes.
For the setting of Table~\ref{tab:compression} ($d'=2$, $p_k'=16$), the Monte Carlo value of $\kappa_I$
differs from $\kappa_{\mathrm{bin}}(m,256)$ by less than $6\times10^{-4}$ for every $m$ between $16$ and
$1024$.

\section{Cross-Covariance Statistics}
\label{sec:crosscov}

\subsection{The cross-covariance tensor}
Assume $y$ and $\ten X$ are centred and define $\ten C_{xy}=\E[y\,\ten X]$ and its sample version
$\wh{\ten C}_{xy}=n^{-1}\sum_i\tilde y_i\ten X_i$.

\begin{proposition}
\label{prop:gradient}
Let $\mathcal L(\ten B)=\tfrac12\E(y-\langle\ten B,\ten X\rangle)^2$. Then $\nabla\mathcal L(\ten 0)=-\ten C_{xy}$.
If moreover $\Cov(\mathrm{vec}\,\ten X)=\Sigma_D\otimes\cdots\otimes\Sigma_1$ (separable covariance
\cite{hoff2011separable}) and \eqref{eq:model-linear} holds, then
$\ten C_{xy}=\ten B\times_1\Sigma_1\cdots\times_D\Sigma_D$.
\end{proposition}

The first statement is the tensor form of the argument behind marginal screening \cite{fan2008sure}; the
second follows from $\Cov(\mathrm{vec}\,\ten X,y)=\Cov(\mathrm{vec}\,\ten X)\,\mathrm{vec}\,\ten B$
\cite{genovese2012comparison} and the correspondence between Kronecker products and mode products
\cite{kolda2009tensor}. Under \eqref{eq:cp} with factors independent across modes and components, mean
zero, and $\Cov(x^{(k,r)})=\Sigma_k$ for all $r$, the covariance is $R\,\Sigma_D\otimes\cdots\otimes\Sigma_1$,
which is separable.

\subsection{Spectral-entropy mode ranking}
\label{sec:semr}
SEMR is a companion construction for dense or CP-factored covariates. It is not used inside the pipeline
of Section~\ref{sec:pipeline}; it is evaluated as a separate predictor in Section~\ref{sec:simulations}, and
its role in this paper is to motivate the cross-covariance energy of Section~\ref{sec:cce}, which extends
$\ten C_{xy}$ to mode subsets and is used by the pipeline.

Proposition~\ref{prop:gradient} suggests the precision-weighted proxy
\begin{equation}
\ten B_{\mathrm{proxy}}=\wh{\ten C}_{xy}\times_1\wh\Sigma_1^{-1}\cdots\times_D\wh\Sigma_D^{-1},
\label{eq:proxy}
\end{equation}
which at the population level, under the conditions of Proposition~\ref{prop:gradient} and with the
covariance normalization of Proposition~\ref{prop:cp-gram}, is a positive multiple of $\ten B$; the
multiple does not affect the normalized spectra used below. With estimation error $\wh{\ten C}_{xy}=\ten C_{xy}+\ten E$,
the proxy contains $\ten E\times_1\wh\Sigma_1^{-1}\cdots\times_D\wh\Sigma_D^{-1}$, which amplifies error
along low-variance directions; the estimation error of $\wh{\ten C}_{xy}$ itself has squared norm of order
$\Var(y)\,\E\|\ten X\|_F^2/n$, which grows with $P$. Isotropic covariances $\Sigma_k=\omega_k^2I$ do not
affect the normalized spectra below, so precision weighting matters only for anisotropic $\Sigma_k$.

\paragraph{Invertibility.} The mode-$k$ estimate pools all mode-$k$ fibres of all observations. For dense
covariates its rank is at most $\min(p_k,nP/p_k)$, and for CP-factored covariates, whose mode-$k$ fibres lie
in the span of $\{x_i^{(k,r)}\}_r$, at most $\min(p_k,nR)$; it is singular when $p_k>nR$ in the CP case. In
every computation we therefore use
\begin{equation}
\wh\Sigma_k+\eta\,\frac{\mathrm{tr}(\wh\Sigma_k)}{p_k}\,I_{p_k},\qquad \eta=10^{-3},
\label{eq:sigma-reg}
\end{equation}
in place of $\wh\Sigma_k$, which is invertible whenever $\wh\Sigma_k\ne0$. The exact algebraic identities
below (Proposition~\ref{prop:cp-gram} and the cost statements) hold verbatim with this replacement, since
it acts only on the $p_k\times p_k$ matrices. The population statements (the proxy being a multiple of
$\ten B$, Remark~\ref{rem:rank-bound} and Proposition~\ref{prop:sparse-semr}(b)) are made for the
unregularized covariances, $\eta=0$; with $\eta>0$ they hold only approximately, because
$\Sigma_k(\Sigma_k+\eta\,\mathrm{tr}(\Sigma_k)p_k^{-1}I)^{-1}\ne I$. In our simulations $nR\ge600$ exceeds
every $p_k$, so the regularization is small relative to the estimate.

Let $\sigma_{k,1}\ge\sigma_{k,2}\ge\cdots$ be the singular values of the mode-$k$ unfolding of
$\ten B_{\mathrm{proxy}}$, $s_{k,i}=\sigma_{k,i}^2/\sum_j\sigma_{k,j}^2$ and $H_k=-\sum_is_{k,i}\ln s_{k,i}$.
Following \cite{roy2007effective} with squared singular values, define
\begin{equation}
\erank_2(k)=\exp(H_k),\qquad \gamma_k=\frac{H_k}{\ln p_k}=\frac{\ln\erank_2(k)}{\ln p_k}\in[0,1].
\label{eq:gamma}
\end{equation}
The Frobenius norm is the same for every unfolding \cite{kolda2009tensor}, so $\gamma_k$ compares how that
common energy is spread across the singular directions of each mode.

\begin{remark}[Low CP rank bounds the score]
\label{rem:rank-bound}
If $\ten B$ has CP rank $R_B$, every unfolding $B_{(k)}$ has rank at most $R_B$, so at most $R_B$ of the
$s_{k,i}$ are nonzero, $H_k\le\ln R_B$ and
\[
\gamma_k\le\min\Big\{1,\frac{\ln R_B}{\ln p_k}\Big\},\qquad \erank_2(k)\le R_B .
\]
At the population level and under the separability condition of Proposition~\ref{prop:gradient}, the
proxy is a positive multiple of $\ten B$, so in a low-rank regime $\gamma_k$ is small even when $p_k$ is large. The sample
proxy has full rank because of estimation error, which is why the targeted variant below uses the
effective rank, and why sparsification (Section~\ref{sec:sparse-semr}) matters in practice.
\end{remark}

\begin{remark}[Compressibility is not relevance]
\label{rem:compressibility}
A rank-one $\ten B=u_1\otimes\cdots\otimes u_D$ has $\gamma_k=0$ in every mode regardless of
$\|\ten B\|_F$; $\gamma_k$ indicates how few directions suffice to represent the signal in mode $k$, not
whether mode $k$ is relevant. For $D=2$ the two unfoldings share their singular values, so $\gamma_1$ and
$\gamma_2$ differ only through $\ln p_1$ and $\ln p_2$; SEMR is intended for $D\ge3$.
\end{remark}

SEMR sets a mode-$k$ projection dimension from the spectrum and compresses $\ten X_i$ to
$\ten X_i\times_1H_1\cdots\times_DH_D$. Two variants are considered.
\begin{itemize}[leftmargin=*]
\item \emph{Random} (the original design, compatible with the mode-wise projections of
\cite{casarin2025compressed}): $\eta_k=\max(\eta_{\min},\lfloor p_kf(\gamma_k)\rfloor)$ for a
non-decreasing $f:[0,1]\to[0,1]$, and $H_k\in\R^{\eta_k\times p_k}$ has i.i.d.\ Gaussian entries. The
allocation rule $f$ is a user choice that the theory does not determine; SEMR specifies the score
$\gamma_k$, not an optimal allocation.
\item \emph{Targeted}: $\eta_k=\max(\eta_{\min},\lceil\erank_2(k)\rceil)$ and $H_k$ consists of the leading
$\eta_k$ left singular vectors of the mode-$k$ unfolding of $\ten B_{\mathrm{proxy}}$, computed from
training data only.
\end{itemize}
A random $H_k$ of small dimension is unlikely to contain the relevant directions, so small $\eta_k$ is
harmful for the random variant even when $\ten B$ is compressible; the targeted variant uses the directions
that the spectrum already identifies. Per-mode Johnson--Lindenstrauss guarantees
\cite{johnson1984extensions, dasgupta2003elementary} hold for each $H_k$ separately, and for a rank-one
tensor the distortions multiply across modes, so they do not by themselves give a tensor-level embedding
bound. A downstream CP model of rank $R_B$ fitted to the projected tensor needs $\eta_k\ge R_B$ to avoid
truncating the factors when the mode-$k$ factors of $\ten B$ are linearly independent; the uniqueness condition $\sum_kk_k\ge2R_B+D-1$ on Kruskal ranks
\cite{kruskal1977three, sidiropoulos2000uniqueness} is sufficient, not necessary, for identifiability.

\begin{algorithm}[t]
\caption{Spectral-entropy mode ranking (SEMR)}
\label{alg:semr}
\begin{algorithmic}[1]
\Require $\{(y_i,\ten X_i)\}_{i=1}^n$; optional retained coordinates $J_k\subseteq[p_k]$; $\eta_{\min}$; variant.
\State $\tilde y\gets y-\bar y$; $\wh{\ten C}_{xy}\gets n^{-1}\sum_i\tilde y_i\ten X_i$
\State Estimate $\wh\Sigma_k$ from the centred mode-$k$ unfoldings and regularize it as in \eqref{eq:sigma-reg}, $k=1,\ldots,D$
\State $\ten B_{\mathrm{proxy}}\gets\wh{\ten C}_{xy}\times_1\wh\Sigma_1^{-1}\cdots\times_D\wh\Sigma_D^{-1}$
\For{$k=1,\ldots,D$}
\State Compute the singular values and left singular vectors of the mode-$k$ unfolding of $\ten B_{\mathrm{proxy}}$
\State Compute $\gamma_k$ and $\erank_2(k)$ by \eqref{eq:gamma}; set $\eta_k$ and $H_k$ by the chosen variant
\EndFor
\State \Return $\{H_k,\gamma_k\}_{k=1}^D$
\end{algorithmic}
\end{algorithm}

\paragraph{Dense cost.} With $\ten X_i$ stored densely, $\wh{\ten C}_{xy}$ costs $O(nP)$; the mode
covariances cost $O(nPp_k)$ each, since forming $X_{(k)}X_{(k)}^\top$ for a $p_k\times(P/p_k)$ unfolding
costs $O(Pp_k)$ per observation; their inverses cost $O(p_k^3)$; the mode products and unfolded SVDs cost
$O(Pp_k)$ per mode. The total is $O(nP\sum_kp_k+\sum_kp_k^3)$.

\subsection{Exact evaluation from CP factors}
\label{sec:semr-cp}
Under Assumption~\ref{ass:oracle} none of the quantities in Algorithm~\ref{alg:semr} requires a
$P$-dimensional object. Index the pairs $(i,r)$ by $a=1,\ldots,nR$, let $\mat F_k\in\R^{nR\times p_k}$ have
rows $(x_i^{(k,r)})^\top$, let $\mat G_k=\mat F_k\mat F_k^\top$, $\mat M_k=\bigcirc_{l\neq k}\mat G_l$ (Hadamard
product over $l\neq k$), $\tilde y_a=\tilde y_{i(a)}$, and let $\mat\Delta$ be the $nR\times nR$ matrix with
$\Delta_{ab}=1$ if $i(a)=i(b)$ and $0$ otherwise.

\begin{proposition}[$P$-free SEMR]
\label{prop:cp-gram}
Let $\wh\Sigma_k=\big(\sum_i\bar X_{i(k)}\bar X_{i(k)}^\top\big)/(nP/p_k)$ with $\bar{\ten X}_i=\ten X_i-n^{-1}\sum_{i'}\ten X_{i'}$. Then
\begin{equation}
\frac{nP}{p_k}\wh\Sigma_k=\mat F_k^\top(\mat M_k\circ\mat\Delta)\mat F_k-\frac1n\mat F_k^\top\mat M_k\mat F_k .
\label{eq:sigma-cp}
\end{equation}
With $\mat W_k=\mat F_k\wh\Sigma_k^{-1}$, $\tilde{\mat G}_k=\mat W_k\mat W_k^\top$ and
$\tilde{\mat M}_k=\bigcirc_{l\ne k}\tilde{\mat G}_l$, the mode-$k$ unfolding $B_{(k)}$ of
$\ten B_{\mathrm{proxy}}$ satisfies
\begin{equation}
B_{(k)}B_{(k)}^\top=\frac1{n^2}\,\mat W_k^\top\big((\tilde y\tilde y^\top)\circ\tilde{\mat M}_k\big)\mat W_k .
\label{eq:gram-cp}
\end{equation}
Hence $\gamma_k$, $\erank_2(k)$ and the left singular vectors of $B_{(k)}$ are obtained exactly from the
eigen-decomposition of the $p_k\times p_k$ matrix \eqref{eq:gram-cp}, in
$O\big((nR)^2(D+\sum_kp_k)+nR\sum_kp_k^2+\sum_kp_k^3\big)$ time and $O(D(nR)^2)$ memory, with no dependence
on $P$.
\end{proposition}

The proof (Appendix~\ref{app:proofs-cross}) writes every quantity as a sum over pairs of rank-one terms and
uses $\langle\bigotimes_lu_l,\bigotimes_lv_l\rangle=\prod_l\langle u_l,v_l\rangle$. The same identities with
$\mat F_k$ in place of $\mat W_k$ give the unweighted Gram $\wh C_{(k)}\wh C_{(k)}^\top$ of
$\wh{\ten C}_{xy}$, whose diagonal is used below.

\subsection{Mode-wise sparsification}
\label{sec:sparse-semr}
For each mode define the \emph{flattened energies}
\begin{equation}
e_{k,j}=\big\|\,\text{$j$-th row of }\wh C_{(k)}\big\|^2,\qquad j=1,\ldots,p_k,
\label{eq:energies}
\end{equation}
retain the $\bar p_k$ coordinates with the largest $e_{k,j}$, and run Algorithm~\ref{alg:semr} on the
sub-tensor indexed by $J_1\times\cdots\times J_D$. With $\bar P=\prod_k\bar p_k$:

\begin{proposition}[Sparse SEMR]
\label{prop:sparse-semr}
(a) For dense covariates the sparsified procedure costs $O\big(nP+n\bar P\sum_k\bar p_k+\sum_k\bar p_k^3\big)$ time,
compared with $O(nP\sum_kp_k+\sum_kp_k^3)$ for Algorithm~\ref{alg:semr}; for CP-factored covariates the
energies are the diagonal of $\wh C_{(k)}\wh C_{(k)}^\top$ from Proposition~\ref{prop:cp-gram}.
(b) Assume the linear tensor model \eqref{eq:model-linear} and the separable covariance of
Proposition~\ref{prop:gradient}. Suppose $\ten B$ is supported on $J_1^\star\times\cdots\times J_D^\star$, each $\Sigma_k$ is
block-diagonal with respect to $(J_k^\star,[p_k]\setminus J_k^\star)$, every mode-$k$ slice of $\ten C_{xy}$
indexed by $j\in J_k^\star$ is nonzero, and $\bar p_k\ge|J_k^\star|$, and let the covariances be unregularized
($\eta=0$ in \eqref{eq:sigma-reg}). Then the population energies retain
$J_k^\star\subseteq J_k$, and the population proxy computed on $J_1\times\cdots\times J_D$ has, in every mode, the same
nonzero singular values as the full proxy up to a common positive factor, hence the same normalized spectrum
$\{s_{k,i}\}$. In particular $\erank_2(k)$ is unchanged and $\gamma_k$ changes only through the
normalization $\ln\bar p_k$ versus $\ln p_k$.
\end{proposition}

Part (a) answers the computational question directly: the $\sum_kp_k$ factor multiplying $nP$ comes from
the mode covariances, and after sparsification these are estimated on the retained sub-tensor. Because
$\gamma_k$ and $\erank_2(k)$ are invariant to rescaling $\wh\Sigma_k$, estimating $\Sigma_k[J_k,J_k]$ on
the sub-tensor, which multiplies it by $\mathrm{tr}(\bigotimes_{l\ne k}\Sigma_l[J_l,J_l])$ instead of
$\mathrm{tr}(\bigotimes_{l\ne k}\Sigma_l)$, does not change the spectra. Table~\ref{tab:timing} reports
timings.

\subsection{Cross-covariance energy on mode subsets}
\label{sec:cce}
$\ten C_{xy}$ involves all $D$ modes. A signal of the form \eqref{eq:model-comp} with $A\subsetneq[D]$ and
mean-zero factors in the remaining modes has $\ten C_{xy}=0$, and SEMR sees nothing. We therefore define, for
each component $r$ and mode subset $A$, the order-$|A|$ cross-covariance tensor and its energy,
\begin{equation}
\ten C^{(A,r)}=\E\Big[y\bigotimes_{k\in A}x^{(k,r)}\Big],\qquad \mathcal E_{A,r}=\|\ten C^{(A,r)}\|_F^2 .
\label{eq:cce-pop}
\end{equation}
Let $\check{\mat G}_k^{(r)}=\check{\mat X}^{(k,r)}(\check{\mat X}^{(k,r)})^\top$ be the $n\times n$ Gram matrix of
standardized mode-$k$ factors. Since
$\langle\bigotimes_{k\in A}u_k,\bigotimes_{k\in A}v_k\rangle=\prod_{k\in A}\langle u_k,v_k\rangle$, the
Hadamard product $\bigcirc_{k\in A}\check{\mat G}_k^{(r)}$ is the linear Gram matrix of the product features
$\bigotimes_{k\in A}\check x_i^{(k,r)}$, and
\begin{equation}
\wh{\mathcal E}_{A,r}=\CKA_0\Big(y,\ \bigcirc_{k\in A}\check{\mat G}_k^{(r)}\Big)
\label{eq:cce}
\end{equation}
is a normalized, diagonal-free dependence score whose numerator estimates $n^2\mathcal E_{A,r}$ up to
centring terms (Section~\ref{sec:cka}); it is dimensionless and is used for ranking, not as an estimate of
$\mathcal E_{A,r}$ itself. For $A=[D]$, with unstandardized factors and summation over pairs of components, the
numerator equals $n^2\|\wh{\ten C}_{xy}\|_F^2$ up to the centring of the Gram matrix and the deleted
diagonal. The Gram
matrices are computed once, in $O(Rn^2\sum_kp_k)$ time, the same order as the mode-level distance
correlations, and each subset then costs $O(Rn^2|A|)$.

\begin{proposition}[Population identification of the active subset]
\label{prop:subset-id}
Assume \eqref{eq:model-comp}, with factors $x^{(k,r)}$ independent across $(k,r)$, mean zero, with finite
second moments and covariances $\Sigma_{k,r}$, independent of $\varepsilon$, which has finite mean.
\begin{enumerate}[label=(\alph*)]
\item $\mathcal E_{A,r}=0$ unless $r\in S$ and $A$ equals the active subset $A^\star$.
\item For $r\in S$, $\ten C^{(A^\star,r)}=\ten W_r\times_{k\in A^\star}\Sigma_{k,r}$, so $\mathcal E_{A^\star,r}>0$
whenever $\ten W_r\ne0$ and each $\Sigma_{k,r}$ is nonsingular.
\item If $|A^\star|\ge2$ then $\E[y\,x^{(k,r)}]=0$ for every single mode $k$; a single-mode statistic can
detect mode $k\in A^\star$ only through features of the conditional law of $y$ given $x^{(k,r)}$ other than
its mean.
\item If the response is a sum of terms of the form \eqref{eq:model-comp} with distinct subsets
$A_1^\star,\ldots,A_J^\star$, then $\mathcal E_{A,r}>0$ only for $A\in\{A_1^\star,\ldots,A_J^\star\}$, under
the corresponding nondegeneracy conditions.
\end{enumerate}
\end{proposition}

Only second moments are needed for the population identification statements, for every order $|A|$: by independence across modes and components, each entry of
$y\bigotimes_{k\in A}x^{(k,r)}$ is a sum of products in which every factor $x^{(k,r')}$ appears at most
twice, so its expectation factorizes into first and second moments. Higher moments are needed for the
variance of the estimate \eqref{eq:cce}, not for the population statements.

Part (c) explains why marginal distance correlation performs poorly on multiplicative signals: for
$y=\langle a,x^{(1)}\rangle\langle b,x^{(2)}\rangle+\varepsilon$, the conditional mean of $y$ given
$x^{(1)}$ is zero and only its conditional variance, $\langle a,x^{(1)}\rangle^2b^\top\Sigma_2b+\sigma^2$,
depends on $x^{(1)}$.

\paragraph{Coordinate energies within a subset.} For a selected subset $A$, mode $k\in A$ and component
$r$, the energy of the $j$-th mode-$k$ slice of $\ten C^{(A,r)}$ is estimated by
\begin{equation}
\wh e_{k,j}^{(r)}=\sum_{i\ne i'}\tilde y_i\tilde y_{i'}\check x_{ij}^{(k,r)}\check x_{i'j}^{(k,r)}
\Big[H\Big(\bigcirc_{l\in A\setminus\{k\}}\check{\mat G}_l^{(r)}\Big)H\Big]_{ii'},
\label{eq:coord-energy}
\end{equation}
with the bracket replaced by $1$ when $A=\{k\}$. Under the conditions of Proposition~\ref{prop:subset-id}
and $\Sigma_{k,r}$ block-diagonal with respect to the support of $\ten W_r$, the population slice energy is
zero off the support, as in Proposition~\ref{prop:sparse-semr}(b). Given the Hadamard product, the cost is
$O(n^2p_k)$ per $(k,r)$.

\section{A Screening-and-Sketching Pipeline}
\label{sec:pipeline}

The pipeline has five stages: (1) mode scoring; (2) mode selection, followed by (2b) component screening;
(3) coordinate screening within the selected modes; (4) TensorSketch compression of the retained CP
structure; (5) ridge regression averaged over $B$ randomized repetitions. Stages 1--3 use the standardized
factors of Convention~\ref{conv:standardize}; Stage 4 uses the original factors. Two screening statistics
are available for Stages 1, 2b and 3: distance correlation (the \emph{dCor pipeline}) and cross-covariance
energy (the \emph{CCE pipeline}).

\subsection{Stage 1: mode scoring}
\label{sec:stage1}
\paragraph{dCor.} For each $(k,r)$ compute
\begin{equation}
\wh\rho_{k,r}=\wh{\dCor}\big(y,\check{\mat X}^{(k,r)}\big),\qquad
s_k=\frac{g(\wh\rho_{k,1},\ldots,\wh\rho_{k,R})}{p_k^{\alpha}},\qquad g\in\{\mathrm{mean},\max\},\ \alpha\ge0 .
\label{eq:rho}
\end{equation}
This is the grouped DC-SIS statistic \cite{li2012feature} with the mode-$k$ factor as the group. The
penalty $p_k^{-\alpha}$ is a heuristic for the inflation of distance correlation with dimension; it has no
effect when all $p_k$ are equal, as in our simulations. A single exponent $\alpha$ is shared by all modes:
the penalty is meant to correct a dimension effect that is a property of the statistic, not of a
particular mode, and mode-specific exponents could reorder the modes arbitrarily. When the $p_k$ differ,
$\alpha$ is a tuning parameter to be chosen by cross-validation within the training set. The aggregator
$g=\max$ is systematically inflated relative to $g=\mathrm{mean}$ even under independence, since it is the
maximum of $R$ noisy statistics, and it favours modes with many components only by chance; we use
$g=\mathrm{mean}$ by default.

\paragraph{CCE.} For a maximum order $q$, let $\mathcal A_q=\{A\subseteq[D]:1\le|A|\le q\}$ and score each
candidate by $s_A=\max\{0,\,g(\wh{\mathcal E}_{A,1},\ldots,\wh{\mathcal E}_{A,R})\}$ with
$\wh{\mathcal E}_{A,r}$ from \eqref{eq:cce}. With $q=2$ there are $D(D+1)/2$ candidates.

\paragraph{Cost.} The dCor scores cost $O(Rn^2\sum_kp_k)$ time and $O(n^2)$ peak memory, since multivariate
distance correlation needs $n\times n$ distance matrices; the fast univariate algorithm does not apply. The
CCE scores cost $O(Rn^2\sum_kp_k+Rn^2q|\mathcal A_q|)$ time and $O(DRn^2)$ memory if all Gram matrices are
kept, plus $O(LRn^2|\mathcal A_q|)$ time and $O(nL)$ memory for the permutation threshold of Stage~2.
Neither depends on $P$.

\subsection{Stage 2: power-weighted selection}
\label{sec:stage2}
Given nonnegative scores $s_1,\ldots,s_N$ over $N$ items and $\delta\ge0$, set
\begin{equation}
w_\ell(\delta)=\begin{cases}s_\ell^{\delta},&\delta>0,\\ \mathbf 1\{s_\ell>0\},&\delta=0,\end{cases}
\label{eq:weights}
\end{equation}
with the uniform fallback $w_\ell=1$ for all $\ell$ if every score is zero. The case $\delta=0$ is defined
separately because $0^0$ is ambiguous; the parameter ranges over $\delta\in[0,\infty)$, together with the
limit $\delta=\infty$ (deterministic top selection, Proposition~\ref{prop:delta-limit}). The fallback
matters only when no item shows any evidence of dependence with $y$; the scores then carry no
information that could order the items, and uniform weights keep the sampler below well defined instead
of dividing by zero.

\begin{definition}[Successive sampling without replacement]
\label{def:seq-pps}
Given weights $w_1,\ldots,w_N$ and a size $N_0\le N$, set $\mathcal A_0=[N]$ and, for $t=1,\ldots,N_0$,
draw the $t$-th item $K_t$ from the remaining set $\mathcal A_{t-1}$ with
\[
\Pr(K_t=\ell\mid\mathcal A_{t-1})=\frac{w_\ell}{\sum_{\ell'\in\mathcal A_{t-1}}w_{\ell'}},\qquad \ell\in\mathcal A_{t-1},
\]
or uniformly from $\mathcal A_{t-1}$ if the remaining weight $\sum_{\ell'\in\mathcal A_{t-1}}w_{\ell'}$ is
zero; set $\mathcal A_t=\mathcal A_{t-1}\setminus\{K_t\}$. Return $\{K_1,\ldots,K_{N_0}\}$.
\end{definition}

The design has fixed size $N_0$. When fewer than $N_0$ items have positive weight, the remaining draws are
uniform over the zero-weight items rather than stopping early; this keeps the order $d'$ of the retained
tensor, and hence the sketch construction and the meaning of $D_0$ and $p_k^0$ as tuning parameters, the
same across repetitions. With the permutation-thresholded rule used by the CCE pipeline below, the number
of selected modes is instead data-driven.

\begin{proposition}
\label{prop:delta-limit}
Under Definition~\ref{def:seq-pps} with weights \eqref{eq:weights}:
\begin{enumerate}[label=(\alph*)]
\item If $s_{(1)}>s_{(2)}>\cdots>s_{(N)}\ge0$, then as $\delta\to\infty$ the selected set converges in
probability to the top-$N_0$ set.
\item At $\delta=0$ the draws are uniform without replacement over the positive-score items while any
remain, and then uniform over the rest.
\item For every fixed $\delta\in(0,\infty)$ and every pair of items with $s_\ell>s_{\ell'}$, the inclusion
probabilities satisfy $\Pr(\ell\text{ selected})\ge\Pr(\ell'\text{ selected})$, with strict inequality
when $N_0<N$ and all scores are positive.
\end{enumerate}
\end{proposition}

\begin{proof}
(a) At each step the remaining item with the largest score has conditional probability
$\big(1+\sum_{\ell}(s_\ell/s_{\max})^{\delta}\big)^{-1}\to1$, the sum being over the other remaining
items; a finite product of such probabilities tends to one. (b) follows from \eqref{eq:weights} and the
fallback rule. (c) is proved in Appendix~\ref{app:proofs-cross}.
\end{proof}

\begin{remark}[What the limits imply, and the role of fixed $\delta$]
\label{rem:delta-role}
Proposition~\ref{prop:delta-limit} places the sampler between two familiar procedures. At $\delta=\infty$
it is deterministic top-$N_0$ screening, as in sure independence screening \cite{fan2008sure,li2012feature};
at $\delta=0$ it is a random-subspace design that uses the scores only to separate positive from zero
scores, so that the ensemble over $B$ repetitions resembles a random-projection ensemble
\cite{cannings2017random}. For fixed $\delta\in(0,\infty)$ the selection is random, but by part (c) an
item with a higher score is never less likely to be selected, so $\delta$ trades the diversity of the
repetitions against their concentration on the top-scoring items. The value $\delta=0$ is not recommended
for prediction: it discards the ranking, and in our ablation (Table~\ref{tab:ablation}) random selection
with $\delta=\delta'=0$, run without component screening, does not improve on the null model. It is retained as a reference point for the effect of
screening. In the simulations we fix $\delta=\delta'=20$, which, for the scores of
Table~\ref{tab:validation}, selects the top three of ten items with probability $1.000$; the repetitions
then differ mainly through the hash functions and, when scores are close, through the selection.
\end{remark}

\begin{remark}[Selection weights are not inclusion probabilities]
\label{rem:not-inclusion}
The normalized weights $w_\ell/\sum w$ sum to one, not to $N_0$, and are not first-order inclusion
probabilities; designs with prescribed inclusion probabilities \cite{sampford1967sampling} would require
constructing such probabilities first. Renormalizing at each draw is what makes $\delta\to\infty$ yield the
top-$N_0$ set rather than a point mass on the top item.
\end{remark}

\paragraph{dCor.} $\mathcal K$ is a sample of size $D_0$ from the $D$ modes with weights $w_k(\delta)$. The
number of modes $D_0$ is a tuning parameter; we choose it by cross-validation within the training set from
a small grid ($\{1,2\}$ or $\{1,2,3\}$ in Section~\ref{sec:simulations}), since $3^{d'}$ enters the sketch
variance (Theorem~\ref{thm:variance}) and large $d'$ is rarely useful.
\paragraph{CCE.} A collection $\mathcal A_{\mathrm{sel}}=\{A_1,\ldots,A_J\}$ of subsets is selected, and
$\mathcal K=\bigcup_jA_j$. The first subset $A_1$ is drawn from $\{A\in\mathcal A_q:|A|\le D_0\}$ with weights
$w_A(\delta)$, without any threshold, so at least one subset is always selected. Further subsets are drawn
by successive sampling with the same weights, but only from the candidates whose score exceeds a
permutation threshold $\hat t_{\mathcal A}$, and a drawn subset is added if it
contains a mode not yet in $\mathcal K$ and keeps $|\mathcal K|\le D_0$. The threshold $\hat t_{\mathcal A}$ is the
$\lceil(1-\alpha_c)L\rceil$-th smallest of the values $\max_{A\in\mathcal A_q}s_A^{\pi_\ell}$ over $L$
permutations $\pi_\ell$ of $y$, computed once with the Stage~1 scores. The number of selected modes is thus
determined by the data, and $D_0$ acts only as a cap, which we set equal to $q$. If $J=1$ the retained
tensor uses plain factors; if $J\ge2$ it
uses augmented factors (Remark~\ref{rem:augment}), so that every selected subset, and in particular a sum of
terms over different subsets, is representable. For the dCor pipeline $\mathcal A_{\mathrm{sel}}=\{\mathcal
K\}$, and augmentation is an option.

Here $\delta$ controls the concentration of a sampling law; the selected set is discrete and random, so
$\delta$ is chosen by grid search or fixed, not optimized by gradients.

\subsection{Stage 2b: component screening}
\label{sec:stage-comp}
Each of the $R$ components contributes a rank-one term to the sketch \eqref{eq:sketch}. If only components
in $S\subsetneq[R]$ carry signal, the remaining $R-|S|$ components add features whose regression
coefficients must be estimated as zero, and their sketched contributions collide with the signal in the
same $m$ buckets. We therefore score components on the selected modes. Let $\mathcal J_k^{0}$ be the
$p_k^0$ coordinates of mode $k$ with the largest Stage~3 scores aggregated over all $R$ components
(defined in Section~\ref{sec:stage3}), and $\check{\mat G}_k^{(r),0}$ the Gram matrix of
$\check x_i^{(k,r)}[\mathcal J_k^0]$. The component score is
\begin{equation}
c_r=\CKA_0\Big(y,\ \bigcirc_{k\in\mathcal K}\big(\check{\mat G}_k^{(r),0}+a\,\mathbf 1\mathbf 1^\top\big)\Big),\qquad r=1,\ldots,R ,
\label{eq:comp-score}
\end{equation}
with $a=1$ when augmented factors are used and $a=0$ otherwise. Restricting to $\mathcal J_k^0$ keeps the
product kernel from being dominated by coordinates that carry no signal.
A threshold is calibrated by permutation: for $\ell=1,\ldots,L$ recompute all $c_r$ with $y$ replaced by a
random permutation $y^{\pi_\ell}$, and let $\hat t$ be the $\lceil(1-\alpha_c)L\rceil$-th smallest of
the values $\max_rc_r^{\pi_\ell}$. The retained set is $\wh S=\{r:c_r>\hat t\}$, or $\{\arg\max_rc_r\}$ if this is
empty. The same statistic is used in both pipelines. After $\wh S$ is determined, the coordinate scores are
re-aggregated over $\wh S$ only (Stage~3).

\begin{proposition}[Component screening]
\label{prop:comp}
Assume the conditions of Proposition~\ref{prop:subset-id}, take $a=0$ and all coordinates in
\eqref{eq:comp-score}, and let $c_r^{\mathrm{pop}}=\big\|\E\big[y
\bigotimes_{k\in\mathcal K}x^{(k,r)}\big]\big\|_F^2$ be the population numerator of \eqref{eq:comp-score}.
(a) If $r\notin S$, then $y$ is independent of $\{x^{(k,r)}\}_k$ and $c_r^{\mathrm{pop}}=0$. (b) If $r\in S$
and $\mathcal K=A^\star$, then $c_r^{\mathrm{pop}}=\|\ten W_r\times_{k\in A^\star}\Sigma_{k,r}\|_F^2>0$ under
the nondegeneracy conditions of Proposition~\ref{prop:subset-id}(b). (c) If the observations are i.i.d.,
the permutations are drawn independently and uniformly, $y$ is independent of all factors, and $\mathcal K$
and $\{\mathcal J_k^0\}$ are fixed independently of $y$, then
$\Pr(c_r>\hat t\text{ for some }r)\le\alpha_c+1/(L+1)$.
\end{proposition}

Part (c) is the validity of a Monte Carlo max-statistic permutation test under the global null: the
observed maximum and the $L$ permuted maxima are exchangeable. In the pipeline, $\mathcal K$ and
$\{\mathcal J_k^0\}$ are themselves chosen with $y$ in Stages 1--3 and are held fixed across the
permutations, so part (c) does not apply to the pipeline as run; the component screen is then a
post-selection test, and its level is not guaranteed. The null experiment of Table~\ref{tab:support} uses a
fixed mode and all its coordinates, the setting of part (c). Under a partial
null, permuting $y$ also destroys the signal components, and the threshold is only an approximation; the
false-retention rate is therefore reported empirically (Table~\ref{tab:support}).

\begin{remark}[Over-selected modes and augmentation]
\label{rem:augment}
If $\mathcal K\supsetneq A^\star$ contains a mode with mean-zero factors, the product kernel in
\eqref{eq:comp-score} has population numerator zero, and the sketch of Stage 4 represents a product that
includes an irrelevant factor. Appending a constant coordinate, $x\mapsto(x^\top,1)^\top$, removes both
problems: $\bigotimes_{k\in\mathcal K}(x_k^\top,1)^\top$ contains $\bigotimes_{k\in A}x_k$ for every
$A\subseteq\mathcal K$ as a sub-block, so a linear function of the augmented tensor is exactly a sum
$\sum_{A\subseteq\mathcal K}\langle\ten W_A,\bigotimes_{k\in A}x_k\rangle$, and the kernel
$\bigcirc_{k\in\mathcal K}(\check{\mat G}_k^{(r)}+\mathbf 1\mathbf 1^\top)$ has population numerator
$\sum_{A\subseteq\mathcal K}\mathcal E_{A,r}$. The same device is used in tensor fusion networks
\cite{zadeh2017tensor}. The CCE pipeline uses augmented factors, and the augmented component kernel
($a=1$), whenever it selects two or more subsets, as in the additive design of Table~\ref{tab:support};
Table~\ref{tab:additive} evaluates augmentation in Stage 4.
\end{remark}

\paragraph{Cost.} Forming the $R$ product kernels costs $O(Rn^2\sum_{k\in\mathcal K}p_k^0)$, and the
permutation null $O(LRn^2)$ with $O(nL+n^2)$ memory. The result depends only on $\mathcal K$ and
$\{\mathcal J_k^0\}$ and is memoized. The subset threshold $\hat t_{\mathcal A}$ of Stage~2 costs
$O(LRn^2|\mathcal A_q|)$ once.

\subsection{Stage 3: coordinate screening}
\label{sec:stage3}
For each $k\in\mathcal K$ and $r\in\wh S$ compute a per-component coordinate score: in the dCor pipeline the
univariate statistic $\wh\tau_{k,j}^{(r)}=\wh{\dCor}(y,\check x_{\cdot j}^{(k,r)})$, in the CCE pipeline the
energy $\wh e_{k,j}^{(r)}$ of \eqref{eq:coord-energy} computed with the selected subset $A\in\mathcal
A_{\mathrm{sel}}$ that contains $k$ (the first drawn one if several do), not with the union $\mathcal K$.
For an additive signal with $\mathcal A_{\mathrm{sel}}=\{\{1\},\{2\}\}$, the coordinates of each mode are
therefore scored by that mode's own cross-covariance, which is nonzero, rather than by
$\E[y\,x^{(1)}\otimes x^{(2)}]$, which is zero. Aggregate over the retained
components, $t_{k,j}=\max\{0,g'(\{\text{score}_{k,j}^{(r)}\}_{r\in\wh S})\}$, and draw $\mathcal J_k$ of size
$p_k^0$ by Definition~\ref{def:seq-pps} with weights $w_{k,j}(\delta')$. Aggregating only over $\wh S$ keeps
redundant components from diluting the coordinate scores. Proposition~\ref{prop:delta-limit} applies within
each mode with $(\delta',t_{k,j},p_k^0)$ in place of $(\delta,s_\ell,N_0)$.

The per-component scores are computed once per training set and reused across repetitions: the dCor scores
do not depend on $\mathcal K$ and cost $O(Rn\log n\sum_kp_k)$ with the algorithm of
\cite{huoszekely2016fast}; the CCE scores depend on the selected subset and are memoized by it. The
reference implementation evaluates the univariate statistics with vectorized $O(n^2)$ arithmetic, which
gives identical values and is faster at the sample sizes used here. Appendix~\ref{app:caching} compares
caching strategies.

\subsection{Stage 4: TensorSketch of the retained structure}
\label{sec:stage4}
With $d'=|\mathcal K|$ and $p_k'=|\mathcal J_k|$, the retained covariate is
\begin{equation}
\tilde{\ten X}_i=\sum_{r\in\wh S}\bigotimes_{k\in\mathcal K}x_i^{(k,r)}[\mathcal J_k]\in\R^{\times_{k\in\mathcal K}p_k'} ,
\label{eq:reduced-tensor}
\end{equation}
optionally with augmented factors (Remark~\ref{rem:augment}). Stages 1--3 reduce the covariate by \emph{selection}, from dimension $P$ to
$P'=\prod_{k\in\mathcal K}p_k'$ per component; Stage 4 is the only \emph{projection}, from $P'$ to $m$. The
retained tensor is again a CP tensor, so
$\mathbf z_i=\Phi(\tilde{\ten X}_i)\in\R^m$ is computed by \eqref{eq:sketch} in
$O(|\wh S|(\sum_{k\in\mathcal K}p_k'+d'm\log m))$ time without forming the
$\prod_{k\in\mathcal K}p_k'$-dimensional tensor. Theorems~\ref{thm:unbiased-tensor} and \ref{thm:variance}
apply with order $d'$, and Corollary~\ref{cor:retain} shows that a nonzero cross-covariance
$\E[y\tilde{\ten X}]$ survives compression with probability at least $m/(m+3^{d'}-1)$.

A linear function of $\mathbf z_i$ is a linear function of $\tilde{\ten X}_i$. The class of such functions
contains \eqref{eq:model-comp} when $\mathcal K=A^\star$, each $\mathcal J_k$ contains the support of the
$\ten W_r$ in mode $k$, $\wh S=S$, and $\ten W_r$ is common to the components in $S$. If $\wh S\supsetneq S$,
the pooled sum \eqref{eq:reduced-tensor} forces the redundant components to share that coefficient, so the
model is no longer exactly representable. Component-specific coefficients can be accommodated by
concatenating the per-component sketches instead of summing them. Proposition~\ref{prop:representation}
gives the price of the projection: the loss decreases with $m/P'$ but is not negligible at $m=P'$, where
$\kappa_{\mathrm{bin}}(P',P')\approx1-e^{-1}\approx0.63$ (Table~\ref{tab:compression}). When $m\gtrsim P'$,
explicit product features are exact and no more expensive (Table~\ref{tab:ablation}).

\subsection{Stage 5: ridge regression and randomized repetitions}
\label{sec:stage5}
Stack $\mathbf z_i$ into $\mat Z\in\R^{n\times m}$, centre $\mat Z$ and $y$, and set
$\wh\beta=(\mat Z^\top\mat Z+\lambda I_m)^{-1}\mat Z^\top\tilde y$, at cost $O(nm^2+m^3)$. Stages 2--5 are
repeated $B$ times with fresh selections and hash functions, and predictions are averaged,
$\bar{\wh y}_*=B^{-1}\sum_b\wh y_*^{(b)}$. The training sample is not resampled. If the repetitions are
conditionally i.i.d.\ given the training data $\mathcal T$, with conditional mean $\mu(\mathcal T)$ and
conditional variance $v(\mathcal T)$ of $\wh y_*^{(b)}$,
\begin{equation}
\Var(\bar{\wh y}_*)=\frac1B\E[v(\mathcal T)]+\Var(\mu(\mathcal T)),
\label{eq:ensemble-total-variance}
\end{equation}
so $B$ removes the selection-and-hashing variance and leaves the training-sample variance. For fixed
$\mathcal T$ the variance is exactly $v(\mathcal T)/B$ (Table~\ref{tab:validation}).

\begin{algorithm}[t]
\caption{Screening-and-sketching pipeline}
\label{alg:pipeline}
\begin{algorithmic}[1]
\Require Training data with CP factors; statistic (dCor or CCE); $D_0$, $q$, $p_k^0$, $\delta$, $\delta'$, $m$,
$\lambda$, $B$, $L$, $\alpha_c$.
\State Standardize factors for screening (Convention~\ref{conv:standardize})
\State Stage 1: compute mode scores $s_k$ (dCor) or subset scores $s_A$ (CCE), once
\For{$b=1,\ldots,B$}
\State Stage 2: draw $\mathcal K$ (dCor), or $\mathcal A_{\mathrm{sel}}$ and $\mathcal K=\bigcup_jA_j$ (CCE); augment if $|\mathcal A_{\mathrm{sel}}|\ge2$
\State Stage 2b (optional): $\mathcal J_k^0\gets$ top-$p_k^0$ coordinates by scores aggregated over all components, $k\in\mathcal K$
\State \hspace{3.1em}$\wh S\gets$ permutation-calibrated component screen \eqref{eq:comp-score} (memoized)
\State Stage 3: for $k\in\mathcal K$, aggregate coordinate scores (subset of $k$ for CCE) over $\wh S$; draw $\mathcal J_k$ with weights $w(\delta')$
\State Stage 4: draw hash functions; $\mathbf z_i\gets\Phi(\tilde{\ten X}_i)$ by \eqref{eq:sketch} for all $i$
\State Stage 5: fit ridge on $(\mat Z,y)$; store $(\mathcal K,\wh S,\{\mathcal J_k\},\Phi,\wh\beta)$
\EndFor
\State \Return predictor $\ten X_*\mapsto B^{-1}\sum_b\wh y_*^{(b)}$
\end{algorithmic}
\end{algorithm}

\subsection{Cost}
\label{sec:complexity-pipeline}
Table~\ref{tab:cost} collects the costs. Everything is conditional on the CP factors
(Assumption~\ref{ass:oracle}) and excludes hyperparameter tuning, which multiplies the single-fit cost by
the number of folds and grid points. The cost of obtaining the factors is excluded because in the
applications that motivate this work (Section~\ref{sec:intro}) the factors are the primary data and the
$P$-dimensional tensor is never observed. If instead each $\ten X_i$ were observed densely and decomposed,
for example by alternating least squares, each sweep would cost of order $DRP$ per observation
\cite{kolda2009tensor}; this cost grows with $P$, would dominate every entry of Table~\ref{tab:cost}, and
would bring in the approximation and alignment issues discussed after Assumption~\ref{ass:oracle}. At test time only Stages 4--5 are evaluated, in
$O(B|\wh S|(\sum_{k\in\mathcal K}p_k'+d'm\log m)+Bm)$ time per point.

\begin{table}[t]
\centering\small
\begin{tabular}{@{}lll@{}}
\toprule
Stage & Time & Memory\\
\midrule
1, dCor (once) & $O(Rn^2\sum_kp_k)$ & $O(n^2)$\\
1, CCE (once) & $O(Rn^2\sum_kp_k+Rn^2(q+L)|\mathcal A_q|)$ & $O(DRn^2+nL)$\\
2 (per repetition) & $O(D_0D)$ or $O(|\mathcal A_q|)$ & $O(D)$ or $O(|\mathcal A_q|)$\\
2b (memoized) & $O(Rn^2\sum_{k\in\mathcal K}p_k^0+LRn^2)$ & $O(n^2+nL)$\\
3, dCor cache (once) & $O(Rn\log n\sum_kp_k)$ & $O(R\sum_kp_k+n)$\\
3, CCE (memoized by subset) & $O(Rn^2\sum_{k\in\mathcal K}p_k)$ & $O(n^2+R\sum_{k\in\mathcal K}p_k)$\\
4 (per repetition) & $O(n|\wh S|\sum_{k\in\mathcal K}p_k'+n|\wh S|d'm\log m)$ & $O(nm)$\\
5 (per repetition) & $O(nm^2+m^3)$ & $O(nm+m^2)$\\
\midrule
dCor on the vectorized tensor & $O(n^2P)$ & $O(n^2)$\\
\bottomrule
\end{tabular}
\caption{Cost of each stage for one training set, conditional on the CP factors.}
\label{tab:cost}
\end{table}

\subsection{Evaluation protocol}
\label{sec:evaluation}
Every screening statistic depends on $y$, so all screening, selection, standardization and tuning must use
training data only; otherwise test error is optimistically biased. For real data we recommend nested
cross-validation, with CP estimation, if needed, also confined to the training folds. In the simulations of
Section~\ref{sec:simulations}, which draw fresh test sets from the data-generating process, hyperparameters
are chosen by 3-fold cross-validation within the training set, with screening statistics recomputed in
every inner fold, and error is measured on an independent test set.

\section{Simulations}
\label{sec:simulations}

\subsection{Design}
\label{sec:design}
\paragraph{Covariates.} All factors $x_i^{(k,r)}$ are i.i.d.\ $N(0,I_{p_k})$ across $i$, $k$ and $r$. The
true coordinate support in every active mode is $J^\star=\{1,2,3\}$ and $a=(1,1,1)^\top$; we write
$u_i^{(k,r)}=\langle a,x_i^{(k,r)}[J^\star]\rangle$. Components $r>R_{\mathrm{sig}}$ are unrelated to the
response, so $R_{\mathrm{fit}}-R_{\mathrm{sig}}$ is the number of redundant components.

\paragraph{Signals.} The response is $y_i=c\,f_i+\varepsilon_i$ with $\varepsilon_i\sim N(0,1)$ and $c$ chosen
so that $\Var(cf_i)=4$. The oracle mean squared error is therefore $1$ and the error of predicting by the
mean is about $5$. Mode indices below start at $1$.
\begin{itemize}[leftmargin=*]
\item \emph{marginal}: $f_i=\sum_{r\le R_{\mathrm{sig}}}u_i^{(1,r)}$, model \eqref{eq:model-comp} with $A=\{1\}$;
\item \emph{pairwise}: $f_i=\sum_{r\le R_{\mathrm{sig}}}u_i^{(1,r)}u_i^{(2,r)}$, a multiplicative interaction,
$A=\{1,2\}$;
\item \emph{additive}: $f_i=u_i^{(1,1)}+u_i^{(2,1)}$, two single-mode terms;
\item \emph{linear tensor}: $f_i=\sum_{r\le R_{\mathrm{sig}}}\prod_{k=1}^Du_i^{(k,r)}$ with
$R_{\mathrm{sig}}=R_{\mathrm{fit}}$, which is $\langle\ten B,\ten X_i\rangle$ with $\ten B=\bigotimes_k a[J^\star]$
padded with zeros, model \eqref{eq:model-linear};
\item \emph{quadratic}: $f_i=\sum_{r\le R_{\mathrm{sig}}}(u_i^{(1,r)})^2$, a nonlinear single-mode signal;
\item \emph{null}: $f_i=0$.
\end{itemize}
In the robustness experiment of Section~\ref{sec:robust}, the procedures observe
$x_i^{(k,r)}+\tau\xi_i^{(k,r)}$ with independent $\xi_i^{(k,r)}\sim N(0,I_{p_k})$ instead of the factors that
generate $y$; this is a simple surrogate for factor estimation error.

\paragraph{Regimes.} In the \emph{screening regime} $D=8$, $p_k=10$ ($P=10^8$), $n=300$ and test sets have
$2000$ observations; dense methods are infeasible. In the \emph{benchmark regime} $D=3$, $p_k=12$
($P=1728$), $R_{\mathrm{fit}}=3$, $n=300$ and test sets have $1000$ observations, so that methods operating
on the vectorized tensor can be run.

\paragraph{Settings.} Unless stated otherwise: $p_k^0=4$ (one more than the true support), $\delta=\delta'=20$,
$g=g'=\mathrm{mean}$, $\alpha=0$ (all $p_k$ are equal), $L=100$ permutations, $\alpha_c=0.05$, $q=2$ in the
screening regime and $q=3$ in the benchmark regime, and $B=20$ repetitions ($B=5$ during tuning). The sketch
dimension $m\in\{64,128\}$ and ridge penalty $\lambda\in\{0.3,3\}$ are chosen by 3-fold cross-validation
within the training set, together with $D_0\in\{1,2\}$ (screening regime) or $D_0\in\{1,2,3\}$ (benchmark
regime) for the dCor pipeline. For the CCE pipeline $D_0$ is the cap $q$ and the number of selected modes is
determined by the union rule described below. Screening statistics are recomputed in every inner fold. Mean
squared errors are reported as mean (standard error) over independent replicates.

\paragraph{Several subsets.} The CCE pipeline uses the union rule of Section~\ref{sec:stage2} with $L=100$
and $\alpha_c=0.05$; when more than one subset is selected it augments the factors and uses $a=1$ in
\eqref{eq:comp-score}.

\subsection{Checks of the theory}
\label{sec:validation}
Table~\ref{tab:validation} reports three checks. For random rank-two tensors of order $d$ with $p_k=6$,
$2000$ independent hash draws give Monte Carlo means within about two standard errors of the true inner
product, and variances below the bound of Theorem~\ref{thm:variance} by a factor that decreases with $d$:
the bound counts all $3^d-1$ pairing patterns at their Cauchy--Schwarz maximum. For the ensemble, with one
training set, one query point and $100$ independent replications, $B\cdot\Var(\bar{\wh y}_*)$ is roughly
constant in $B$, as \eqref{eq:ensemble-total-variance} predicts with $\Var(\mu(\mathcal T))=0$. For
successive sampling with $10$ fixed scores, the probability of selecting the top three moves from the
uniform value $1/120$ at $\delta=0$ to $1$ by $\delta=20$ (Proposition~\ref{prop:delta-limit}).

\begin{table}[t]
\centering\small
\begin{tabular}{@{}ccccc@{\qquad}cc@{\qquad}cc@{}}
\toprule
\multicolumn{5}{c}{TensorSketch, $2000$ hash draws} & \multicolumn{2}{c}{Ensemble} & \multicolumn{2}{c}{Sampler}\\
\cmidrule(r){1-5}\cmidrule(r){6-7}\cmidrule{8-9}
$d$ & $m$ & true & MC mean (SE) & $\wh\Var/\text{bound}$ & $B$ & $B\cdot\wh\Var$ & $\delta$ & $\wh\Pr(\text{top }3)$\\
\midrule
1 & 128 & 2.30 & 2.30 (0.01) & 0.44 & 1 & 0.095 & 0 & 0.007\\
2 & 128 & 29.33 & 29.12 (0.19) & 0.15 & 5 & 0.079 & 1 & 0.145\\
3 & 32 & 147.83 & 150.90 (2.12) & 0.061 & 10 & 0.083 & 2 & 0.462\\
3 & 128 & 147.83 & 147.19 (1.01) & 0.056 & 20 & 0.071 & 5 & 0.935\\
3 & 512 & 147.83 & 147.39 (0.52) & 0.058 & 40 & 0.089 & 10 & 1.000\\
4 & 128 & 103.84 & 100.34 (2.18) & 0.014 & 80 & 0.078 & 20 & 1.000\\
\bottomrule
\end{tabular}
\caption{Left: TensorSketch inner products between two fixed rank-two tensors; the last column is the
empirical variance divided by the bound $(3^d-1)m^{-1}\|\ten X\|_F^2\|\ten Y\|_F^2$. Middle: ensemble
variance for a fixed training set (marginal signal, screening regime, $R_{\mathrm{fit}}=1$). Right:
probability that successive sampling selects the top three of ten scores ($4000$ draws).}
\label{tab:validation}
\end{table}

\subsection{Computation of SEMR}
Table~\ref{tab:timing} compares Algorithm~\ref{alg:semr} on dense covariates, its sparsified version with
$\bar p_k=4$, and the $P$-free evaluation of Proposition~\ref{prop:cp-gram}, for $n=200$ and $R=3$ under the
linear tensor signal. The spectral scores $\gamma_k$ from the dense and CP evaluations agree to within
$3\times10^{-15}$ in every case, and the sparsified dense and sparsified CP evaluations select identical
coordinates. The dense cost grows with $P\sum_kp_k$; sparsification removes most of it, leaving the $O(nP)$
cross-covariance pass; the CP evaluation is flat in $P$ because its cost depends on $(nR)^2$ and
$\sum_kp_k$ only. The times exclude forming the dense covariates, which the CP evaluation never needs.

\begin{table}[t]
\centering\small
\begin{tabular}{@{}ccrrrrr@{}}
\toprule
$D$ & $p_k$ & $P$ & dense & dense, sparsified & CP factors & CP factors, sparsified\\
\midrule
3 & 8 & 512 & 2.5 & 1.0 & 29.1 & 44.2\\
3 & 16 & 4\,096 & 17.0 & 1.2 & 22.3 & 51.2\\
3 & 24 & 13\,824 & 74.3 & 2.5 & 26.6 & 42.4\\
3 & 32 & 32\,768 & 252.4 & 5.4 & 23.9 & 51.9\\
3 & 40 & 64\,000 & 562.0 & 9.6 & 23.9 & 51.6\\
4 & 8 & 4\,096 & 13.0 & 1.9 & 22.9 & 42.6\\
4 & 12 & 20\,736 & 96.0 & 5.0 & 31.3 & 45.7\\
4 & 14 & 38\,416 & 230.8 & 8.8 & 38.8 & 50.3\\
\bottomrule
\end{tabular}
\caption{Wall-clock time in milliseconds for computing the SEMR spectra ($n=200$, $R=3$, one CPU core).}
\label{tab:timing}
\end{table}

\subsection{Support recovery}
Table~\ref{tab:support} reports, over $50$ replicates in the screening regime with $R_{\mathrm{fit}}=3$ and
$R_{\mathrm{sig}}=1$, how often each pipeline's deterministic selection ($\delta=\delta'=\infty$,
$p_k^0=3$) recovers the active modes exactly, the fraction of true coordinates among those selected, and
the component-screening outcome. Coordinate and component entries are computed on the replicates in which
the modes were recovered. The dCor pipeline is given the true number of active modes, $D_0=|A^\star|$, which
favours it; the CCE pipeline uses the cap $D_0=2$ and selects the number of modes by the union rule of
Section~\ref{sec:stage2}.

For the marginal signal both statistics are perfect. For the pairwise signal, distance correlation
recovers the pair in only $3$ of $50$ replicates, while the energy statistic recovers it in all $50$. The
response is dependent on each active factor, so population distance correlation is positive, but by
Proposition~\ref{prop:subset-id}(c) the linear cross-covariance vanishes and the dependence acts only through
the conditional variance, which is harder for a marginal statistic to detect at this sample size. For the additive signal both statistics find the two
modes, but the energy statistic finds them as two separate singleton subsets, as
Proposition~\ref{prop:subset-id}(d) states, and therefore uses the augmented component kernel. The dCor
pipeline combines the two modes in a plain product kernel, whose population value is zero
(Remark~\ref{rem:augment}); its component screen then fails, and its coordinate scores, aggregated over the
wrongly retained component, are poor. Under the null signal, with the component screen applied to mode $1$ and all its coordinates, a component
passed the permutation threshold in
$9$ of $200$ replicates ($4.5\%$), consistent with the nominal level $\alpha_c=0.05$ of
Proposition~\ref{prop:comp}(c).

\begin{table}[t]
\centering\small
\begin{tabular}{@{}lcccccccc@{}}
\toprule
& \multicolumn{4}{c}{dCor} & \multicolumn{4}{c}{CCE}\\
\cmidrule(r){2-5}\cmidrule{6-9}
Signal & modes & coords & comp.\ kept & false comp. & modes & coords & comp.\ kept & false comp.\\
\midrule
marginal & 1.00 & 1.00 & 1.00 & 0.02 & 1.00 & 1.00 & 1.00 & 0.02\\
pairwise & 0.06 & 0.39 & 1.00 & 0.00 & 1.00 & 1.00 & 1.00 & 0.00\\
additive & 1.00 & 0.45 & 0.22 & 0.78 & 1.00 & 1.00 & 1.00 & 0.04\\
\bottomrule
\end{tabular}
\caption{Support recovery, screening regime ($D=8$, $p_k=10$, $n=300$, $R_{\mathrm{fit}}=3$,
$R_{\mathrm{sig}}=1$, $50$ replicates; dCor with $D_0=|A^\star|$, CCE with cap $D_0=2$). ``modes'': exact recovery of the active modes; ``coords'': fraction of
selected coordinates in $J^\star$; ``comp.\ kept'': the signal component is retained; ``false comp.'': some
redundant component is retained. The dCor pairwise coordinate and component entries rest on $3$ replicates.}
\label{tab:support}
\end{table}

\subsection{Redundant CP rank and interactions}
Table~\ref{tab:redundancy} varies $R_{\mathrm{fit}}\in\{1,2,4,8\}$ with a single signal component, in the
screening regime, for both pipelines with and without component screening ($20$ replicates per cell).

Without component screening, redundancy is costly even when the support is found: for the marginal signal
the error rises from about $1.0$ at $R_{\mathrm{fit}}=1$ to $3.1$, $4.1$ and $4.6$, close to the null value of
$5$. With component screening it is $1.02$, $1.12$ and $1.43$; the larger values and standard errors at
$R_{\mathrm{fit}}\in\{4,8\}$ come from a minority of replicates in which the signal component was not
retained. For the pairwise signal the dCor pipeline does not improve on the null model at any rank, with
or without component screening, because it does not find the active pair. The CCE pipeline with component
screening attains $1.12$ at $R_{\mathrm{fit}}=1$ and $1.55$--$1.64$ with redundancy, against $3.3$--$4.9$
without component screening; with redundancy its median errors are $1.10$--$1.16$, and the means are raised
by $4$ or $5$ of the $20$ replicates, in which the error exceeds $1.5$. Missed multiplicative signals and features diluted by redundant components
are the two situations in which the cross-covariance-based statistic with a component screen improves on
the distance-correlation pipeline; for single-mode linear signals the two statistics perform the same.

\begin{table}[t]
\centering\small
\begin{tabular}{@{}llccccc@{}}
\toprule
Signal & $R_{\mathrm{fit}}$ & oracle & dCor & dCor + comp. & CCE & CCE + comp.\\
\midrule
\multirow{4}{*}{marginal} & 1 & 1.00 (0.01) & 1.02 (0.01) & 1.02 (0.01) & 1.03 (0.01) & 1.04 (0.02)\\
& 2 & 1.00 (0.01) & 3.05 (0.02) & 1.02 (0.01) & 3.05 (0.02) & 1.02 (0.01)\\
& 4 & 1.00 (0.01) & 4.08 (0.02) & 1.12 (0.11) & 4.11 (0.04) & 1.13 (0.11)\\
& 8 & 1.01 (0.01) & 4.59 (0.04) & 1.43 (0.16) & 4.61 (0.04) & 1.43 (0.19)\\
\midrule
\multirow{4}{*}{pairwise} & 1 & 1.00 (0.01) & 4.90 (0.08) & 4.85 (0.10) & 1.12 (0.02) & 1.12 (0.02)\\
& 2 & 0.99 (0.01) & 4.98 (0.09) & 4.95 (0.09) & 3.25 (0.04) & 1.64 (0.22)\\
& 4 & 1.00 (0.01) & 4.99 (0.05) & 4.90 (0.06) & 4.26 (0.05) & 1.55 (0.20)\\
& 8 & 1.01 (0.01) & 5.08 (0.07) & 5.09 (0.07) & 4.85 (0.08) & 1.58 (0.20)\\
\bottomrule
\end{tabular}
\caption{Test mean squared error under redundant CP rank, screening regime ($D=8$, $p_k=10$, $n=300$,
$R_{\mathrm{sig}}=1$, $20$ replicates). The null error is about $5$. ``comp.'': with component screening.}
\label{tab:redundancy}
\end{table}

\subsection{Ablation: which stage matters}
Table~\ref{tab:ablation} removes one element of the CCE pipeline at a time, in the screening regime with
$R_{\mathrm{fit}}=3$, $R_{\mathrm{sig}}=1$, fixed $m=128$, $\lambda=1$, $B=20$ and $10$ replicates. Replacing the
sketch by explicit product features of the retained coordinates changes nothing, because after screening
$P'\le16<m$. Removing component screening costs most of the accuracy, and replacing screening by random
selection ($\delta=\delta'=0$) or sketching all $D=8$ modes, all coordinates and all components with no
screening does not improve on the null model. For this design, the accuracy of the pipeline is due to its
screening stages.

\begin{table}[t]
\centering\small
\begin{tabular}{@{}lcccccc@{}}
\toprule
Signal & oracle & full & explicit features & no comp.\ screen & random selection & sketch only\\
\midrule
marginal & 1.00 (0.01) & 1.01 (0.01) & 1.01 (0.01) & 3.71 (0.03) & 5.00 (0.04) & 5.30 (0.05)\\
pairwise & 1.01 (0.01) & 1.10 (0.02) & 1.08 (0.02) & 3.96 (0.06) & 5.05 (0.07) & 5.38 (0.07)\\
\bottomrule
\end{tabular}
\caption{Ablation of the CCE pipeline, screening regime ($D=8$, $p_k=10$, $n=300$, $R_{\mathrm{fit}}=3$,
$10$ replicates). ``explicit features'': ridge on the $P'$-dimensional retained tensor instead of its sketch;
``random selection'': uniform mode and coordinate selection with no component screen; ``sketch only'':
TensorSketch of all modes, coordinates and components.}
\label{tab:ablation}
\end{table}

\subsection{Compression below the retained dimension}
To isolate the projection step, we fix the support and vary $m$. Here $D=4$, $p_k=32$,
$R_{\mathrm{fit}}=2$, $n=1000$, the pairwise signal has $s^\star\in\{3,16\}$ active coordinates per mode, and
the retained set is the first $16$ coordinates of modes $1$ and $2$ and the signal component, so that
$P'=256$. We compare ridge on the $256$ explicit product features with ridge on TensorSketch features of
dimension $m\in\{16,\ldots,1024\}$ averaged over $B=10$ sketches; $\lambda\in\{0.1,1,10,100\}$ is chosen
by 3-fold cross-validation (with $B=3$ sketches inside the folds) and results are averaged over $5$
replicates. Table~\ref{tab:compression} also shows the
population value $1+4[(1-\kappa_I)^2+\kappa_I(1-\kappa_I)/B]$ from Proposition~\ref{prop:representation}, with
$\kappa_I$ computed by Monte Carlo over $4000$ draws of the TensorSketch hashes for this configuration; it
ignores estimation error.

For every $m\le128$, including $m=16$, the observed error is within about $0.15$ of the population
prediction and far above the explicit fit: at $m=64$, a compression ratio of $4$, the errors are $3.35$ and $3.34$
against a prediction of $3.35$ and an explicit-feature error of about $1.34$. For $m\ge256$ the observed
error exceeds the prediction by the estimation error visible in the explicit fit. Sparse and dense signals
within the retained block behave the same, as the proposition predicts. The projection therefore cannot
be used to compress the regression below $P'$ without a loss of accuracy of the size given by
\eqref{eq:representation}.

\begin{table}[t]
\centering\small
\begin{tabular}{@{}lcccc@{}}
\toprule
Features & $s^\star=3$ & $s^\star=16$ & population prediction & $\kappa_I$\\
\midrule
explicit, $P'=256$ & 1.36 (0.04) & 1.32 (0.03) & 1.00 & ---\\
sketch, $m=16$ & 4.49 (0.14) & 4.41 (0.13) & 4.54 & 0.063\\
sketch, $m=32$ & 4.10 (0.14) & 4.02 (0.06) & 4.11 & 0.125\\
sketch, $m=64$ & 3.35 (0.16) & 3.34 (0.09) & 3.35 & 0.245\\
sketch, $m=128$ & 2.44 (0.15) & 2.48 (0.05) & 2.39 & 0.432\\
sketch, $m=256$ & 1.82 (0.08) & 1.87 (0.06) & 1.63 & 0.632\\
sketch, $m=512$ & 1.60 (0.10) & 1.52 (0.03) & 1.25 & 0.788\\
sketch, $m=1024$ & 1.42 (0.06) & 1.39 (0.02) & 1.09 & 0.885\\
\bottomrule
\end{tabular}
\caption{Test mean squared error of ridge on explicit features ($P'=256$) and on TensorSketch features of
dimension $m$, with fixed oracle support ($n=1000$, $B=10$, $5$ replicates). ``population prediction'':
$1+4[(1-\kappa_I)^2+\kappa_I(1-\kappa_I)/B]$ from Proposition~\ref{prop:representation}, the error of the
averaged population least-squares predictor with infinite $n$, with $\kappa_I$ estimated by Monte Carlo
(standard errors below $6\times10^{-4}$); for explicit features it is the oracle error $1$.}
\label{tab:compression}
\end{table}

\subsection{Nonlinear signals and noisy factors}
\label{sec:robust}
Table~\ref{tab:robust} reports three further designs in the screening regime ($R_{\mathrm{fit}}=3$,
$R_{\mathrm{sig}}=1$, component screening on, $10$ replicates). For the quadratic signal neither pipeline
improves on the null model. The response depends on $x^{(1,1)}$ through a quadratic form, which a linear
function of $\bigotimes_{k\in\mathcal K}x^{(k,r)}$ cannot represent; the cross-covariance energy is also zero
at the population level, since $\E[(u^{(1,1)})^2x^{(1,1)}]=0$. Distance correlation can detect this mode, but
the predictor cannot use it; self-products $x^{(k,r)}\otimes x^{(k,r)}$ would be needed. With factors
observed with noise of standard deviation $\tau=0.5$, the best achievable error given the observed factors
is $1+4(1-0.8)=1.8$ for the marginal signal and $1+4(1-0.8^2)=2.44$ for the pairwise signal, because the
conditional mean of each projection $u$ is shrunk by the factor $1/(1+\tau^2)=0.8$. Both pipelines come
close to this bound for the marginal signal, and the CCE pipeline reaches $2.77$ for the pairwise signal,
where the dCor pipeline again fails.

\begin{table}[t]
\centering\small
\begin{tabular}{@{}lcccc@{}}
\toprule
Signal & best achievable & dCor pipeline & CCE pipeline\\
\midrule
quadratic, exact factors & 1.00 & 5.07 (0.10) & 5.51 (0.14)\\
marginal, noisy factors ($\tau=0.5$) & 1.80 & 2.02 (0.17) & 2.12 (0.27)\\
pairwise, noisy factors ($\tau=0.5$) & 2.44 & 4.97 (0.12) & 2.77 (0.19)\\
\bottomrule
\end{tabular}
\caption{Test mean squared error for a nonlinear signal and for factors observed with noise, screening
regime ($D=8$, $p_k=10$, $n=300$, $R_{\mathrm{fit}}=3$, $10$ replicates). The null error is about $5$.}
\label{tab:robust}
\end{table}

\subsection{Additive signals and augmentation}
The sketch \eqref{eq:sketch} represents a product over the selected modes, so an additive signal across two
modes is not representable without augmentation. Table~\ref{tab:additive} ($10$ replicates, screening
regime, $R_{\mathrm{fit}}=1$, fixed $m=128$, $\lambda=1$) confirms this: the dCor pipeline with $D_0=2$ and
plain factors does worse than with $D_0=1$, which captures one of the two terms, while augmented factors
with $D_0=2$ reach $1.13$. The CCE pipeline selects $\{1\}$ and $\{2\}$ as separate subsets, augments
automatically, and reaches the same error.

\begin{table}[t]
\centering\small
\begin{tabular}{@{}ccccc@{}}
\toprule
oracle & dCor, $D_0=1$ & dCor, $D_0=2$ & dCor, $D_0=2$, augmented & CCE ($D_0\le2$, union rule)\\
\midrule
1.00 (0.01) & 2.49 (0.14) & 5.34 (0.08) & 1.13 (0.02) & 1.13 (0.02)\\
\bottomrule
\end{tabular}
\caption{Test mean squared error for the additive two-mode signal ($10$ replicates).}
\label{tab:additive}
\end{table}

\subsection{Comparison with existing methods}
Table~\ref{tab:benchmark} compares, in the benchmark regime, the two pipelines with the following methods
applied to the same training data. Ridge regression \cite{hoerl1970ridge} and the lasso
\cite{tibshirani1996regression} on $\mathrm{vec}(\ten X_i)$, with penalties chosen by efficient
leave-one-out cross-validation over $15$ log-spaced values in $[10^{-3},10^4]$ (ridge) and by 3-fold
cross-validation over $30$ values (lasso).
DC-SIS \cite{li2012feature}, retaining the $\lfloor n/\log n\rfloor$ coordinates of $\mathrm{vec}(\ten X_i)$
with the largest distance correlation, followed by ridge. CP tensor regression \cite{zhou2013tensor},
fitted by block relaxation with a ridge penalty, with rank in $\{1,2,3\}$ and penalty in $\{0.1,1,10\}$
chosen by 3-fold cross-validation. Mode-wise Gaussian random projection to $6\times6\times6$ followed by
ridge and averaged over $10$ projections, a frequentist stand-in for the compression step of
\cite{casarin2025compressed} (``mode-wise RP''). SEMR with targeted projections followed by ridge, on all
coordinates and after sparsification to $\bar p_k=4$ coordinates per mode. The two pipelines choose between
using and not using component screening by cross-validation. All methods other than the reference code for
the pipelines were reimplemented; no published code was run.

\begin{table}[t]
\centering\small
\begin{tabular}{@{}lccc@{}}
\toprule
Method & linear tensor & pairwise & marginal\\
\midrule
oracle & 0.99 (0.01) & 0.99 (0.02) & 0.99 (0.02)\\
mean only & 4.87 (0.10) & 5.03 (0.08) & 5.16 (0.07)\\
\midrule
ridge on $\mathrm{vec}(\ten X)$ & 4.35 (0.07) & 5.13 (0.09) & 5.25 (0.07)\\
lasso on $\mathrm{vec}(\ten X)$ & 2.27 (0.12) & 5.03 (0.08) & 5.17 (0.07)\\
DC-SIS + ridge & 3.17 (0.19) & 5.93 (0.16) & 6.00 (0.15)\\
CP tensor regression & \textbf{1.19 (0.04)} & 6.92 (0.10) & 7.24 (0.17)\\
mode-wise RP + ridge & 4.70 (0.09) & 5.10 (0.09) & 5.24 (0.07)\\
SEMR, targeted & 4.26 (0.07) & 5.17 (0.09) & 5.27 (0.07)\\
SEMR, targeted, sparsified & 1.96 (0.23) & 5.11 (0.11) & 5.25 (0.06)\\
\midrule
dCor pipeline & 4.87 (0.13) & 4.22 (0.22) & \textbf{1.01 (0.02)}\\
CCE pipeline & 3.33 (0.58) & \textbf{1.06 (0.02)} & \textbf{1.01 (0.02)}\\
\bottomrule
\end{tabular}
\caption{Test mean squared error in the benchmark regime ($D=3$, $p_k=12$, $P=1728$, $R_{\mathrm{fit}}=3$,
$n=300$, $10$ replicates). Linear tensor: all three components carry the signal; pairwise and marginal: one
of three components does.}
\label{tab:benchmark}
\end{table}

The results separate by model. For the linear tensor signal, CP tensor regression, which is correctly
specified for it, has the lowest test error in this benchmark; sparsified SEMR and the lasso come next, and sparsification is what makes SEMR
work: on all coordinates the proxy is dominated by estimation error of order $P/n$ (Section~\ref{sec:semr}).
The CCE pipeline is unstable here: the order-three energy of a product of three twelve-dimensional factors
is weak at $n=300$. In $20$ further training sets from the same design (ancillary script
\texttt{diag\_cce\_order3.py}), the top-scoring candidate was the active set $\{1,2,3\}$ in $17$ and a one- or
two-mode subset in $3$, and such a subset cannot represent the signal.
The dCor pipeline performs poorly because, by Proposition~\ref{prop:subset-id}(c), no single factor has a nonzero linear cross-covariance with the response, so marginal screening has low power. Under the pairwise
and marginal signals with a redundant component, the response is not a linear function of $\ten X_i$, so no
method that is linear in $\mathrm{vec}(\ten X_i)$ can do better than the mean; these columns show the effect
of model misspecification for those methods rather than a defect in them. Among the pipelines, only the CCE
pipeline handles the pairwise signal. Computation times per fit, including tuning, were below one second for
both pipelines, $0.5$--$1$ second for the lasso, about $2.6$ seconds for DC-SIS and about $3.7$ seconds for CP
tensor regression.

\section{Discussion}
\label{sec:discussion}

\paragraph{Summary.} For CP-factored covariates, the choice of screening statistic and the level at which it
is applied determine whether screening followed by sketching predicts well. Distance correlation on single
modes is adequate for single-mode linear signals and has low power for multiplicative signals; the
cross-covariance energy on mode subsets finds them, and under the conditions of
Proposition~\ref{prop:subset-id} its population value is positive precisely on the active subsets.
Redundant CP components can be harmful to procedures that pool all components into the same sketched
representation, and a
permutation-calibrated component screen removes most of the damage. The ablation shows that, in our
designs, accuracy comes from screening: the sketch computes features of the retained tensor without
materializing it, and Proposition~\ref{prop:representation} shows that projecting below the retained
dimension $P'$ costs accuracy that no amount of data recovers. In our correctly specified linear-tensor simulation with small $P$, CP tensor regression has lower test
error than the screening procedures studied here.

\paragraph{What is proved and what is empirical.} Proved: unbiasedness and the second-moment bound of
TensorSketch for arbitrary tensors (Theorems~\ref{thm:unbiased-tensor}, \ref{thm:variance}), the retention
corollary, and the population representation loss of averaged sketch-and-regress predictors
(Proposition~\ref{prop:representation}); exactness and cost of the $P$-free SEMR evaluation
(Proposition~\ref{prop:cp-gram}); cost and population support preservation of sparse SEMR
(Proposition~\ref{prop:sparse-semr}); population identification of active subsets and components
(Propositions~\ref{prop:subset-id}, \ref{prop:comp}(a,b)); global-null validity of the component screen for a
mode and coordinate set chosen independently of $y$ (Proposition~\ref{prop:comp}(c)); monotonicity of the
inclusion probabilities of successive sampling in the scores (Proposition~\ref{prop:delta-limit}(c)); the limits of successive sampling (Proposition~\ref{prop:delta-limit}); and
the ensemble variance identity. Not proved: selection consistency of any sample screening rule, finite-sample
risk bounds, and any guarantee under estimated CP factors. The predictive comparisons of
Section~\ref{sec:simulations} are empirical and limited to the designs studied.

\paragraph{Limitations.}
\begin{itemize}[leftmargin=*]
\item \emph{Observed factors.} All results assume Assumption~\ref{ass:oracle}. With estimated factors, CP
approximation error, the choice of $R$, and permutation and scaling ambiguities across observations all
affect every screening statistic. Additive factor noise (Table~\ref{tab:robust}) is only a surrogate for this.
\item \emph{Representable signals.} The predictor is linear in the retained product tensor. Signals that are
nonlinear within a mode, such as the quadratic design, are not representable, and the cross-covariance
energy does not detect them.
\item \emph{Power at high order.} The energy of an order-$|A|$ product kernel is estimated from $n^2$ pairs of
products of $|A|$ inner products, and its signal-to-noise ratio decreases with $|A|$ and
$\prod_{k\in A}p_k$. In the benchmark this made the CCE pipeline unreliable for a three-way linear tensor
signal.
\item \emph{Pooled sketch.} Summing the sketches of the retained components imposes a common coefficient
tensor across them; a retained redundant component enters at full weight.
\item \emph{Quadratic cost in $n$.} Both screening statistics need $n\times n$ matrices, so time and memory
grow as $n^2$.
\item \emph{Partial nulls and selection.} The permutation threshold for component screening is exact only
under the global null and for a mode and coordinate set that does not depend on $y$; in the pipeline both
are selected with $y$, so its level is not guaranteed.
\item \emph{Heuristic choices.} The dimension penalty $p_k^{-\alpha}$, the aggregators $g,g'$, the SEMR mapping
from $\gamma_k$ to $\eta_k$ and the fixed $\delta=\delta'=20$ are design choices; $\alpha$ was not exercised.
\item \emph{Baselines.} Competing methods were reimplemented rather than run from their authors' code, and the
Bayesian methods \cite{guhaniyogi2017bayesian, casarin2025compressed} were represented only by a frequentist
analogue of their compression step.
\item \emph{Real data.} No real-data application is reported; the planned evaluation is described below.
\end{itemize}

\paragraph{Future work.} Natural methodological next steps are screening under estimated CP factors,
selection-consistency results for the energy statistic under sub-Gaussian factors, energy statistics
restricted to screened coordinates to improve power at high order, self-product and augmented features for
nonlinear and additive signals, and component-specific coefficients via concatenated sketches.

\paragraph{Planned real-data evaluation.} We plan to replace the simulated designs of
Section~\ref{sec:simulations} with the public datasets of Section~\ref{sec:intro}, in two steps.
\begin{itemize}[leftmargin=*]
\item \emph{CP-structured data, for the pipeline.} MovieLens \cite{harper2015movielens} is the first target:
its 100K, 1M and 25M releases share one format, so the same code serves as a correctness check at small
scale and as a test of the $P$-free cost at large scale. The NYC taxi records \cite{nyctlc} provide very
large $n$, Instacart \cite{instacart2017} a second recommender-type dataset with a different vocabulary, and
PAMAP2 \cite{reiss2012introducing} a small order-three sensor-fusion problem for fast iteration. Two
features of these data are not covered by the present theory. Indicator factors are not mean-zero and need not be
independent across modes, so Propositions~\ref{prop:subset-id} and~\ref{prop:comp} do not apply as
stated. In PAMAP2 the time windows come from nine subjects and are dependent, so training and test sets
must be split by subject.
\item \emph{Dense multi-way data, for SEMR and for CP estimation.} GTEx \cite{gtex2020atlas} and Add Health
\cite{harris2019cohort} have modes with different covariance structures, which is where precision weighting
should matter; ABIDE \cite{dimartino2014autism} and ADHD-200 \cite{bellec2017neuro} have two modes indexing the
same brain regions. All four are order-two per observation, so by Remark~\ref{rem:compressibility} the two
modes share their effective rank, and the comparison concerns the projection directions and the effect of
precision weighting rather than mode ranking. Running the pipeline on them requires estimating the factors
within each training fold, which is also the natural test of the observed-factor assumption. Practical
issues include donors with tissues that were not sampled in GTEx and site effects in the fMRI collections.
\end{itemize}
Predictive accuracy will be measured by nested cross-validation (Section~\ref{sec:evaluation}), against the
baselines of Table~\ref{tab:benchmark} wherever the dense covariate can be formed.

\section*{Acknowledgements}
The author thanks his advisor, Professor Minerva Mukhopadhyay (Indian Statistical Institute, Kolkata),
for guiding this project, and Annesha Deb (Indian Institute of Technology Kanpur) for discussions on
related work on compressed tensor regression with distance-correlation-based mode utilities.

\section*{Code availability}
Python code that reproduces every table in Section~\ref{sec:simulations} accompanies this manuscript as
an ancillary file, with fixed random seeds; the timings in Table~\ref{tab:timing} depend on the machine.

\appendix
\section{Hash Families}
\label{app:hash}
A family $\mathcal H$ of functions $[p]\to\{0,\ldots,m-1\}$ is $t$-wise independent if for distinct keys
$i_1,\ldots,i_t$ and any buckets $j_1,\ldots,j_t$, $\Pr_{h\in\mathcal H}(h(i_1)=j_1,\ldots,h(i_t)=j_t)=m^{-t}$.
We treat the hash families of Assumption~\ref{ass:hash} abstractly. The reference implementation uses
mutually independent, fully random hash tables, which satisfy the stated independence and uniformity
conditions exactly; other 2-wise and 4-wise independent constructions, for example polynomial families in
the universal-hashing framework of \cite{carterwegman1979universal}, can be substituted
when storing tables of total size $O(\sum_kp_k)$ is undesirable. For a Rademacher sign hash that is
4-wise independent, $\E[s(a)s(b)s(c)s(e)]=1$ if every distinct value among $a,b,c,e$ occurs an even number
of times and $0$ otherwise; for a 2-wise independent one, $\E[s(a)s(b)]=\mathbf 1\{a=b\}$.

\section{Proofs for Section~\ref{sec:sketch}}
\label{app:proofs-sketch}

Write $Z=\langle\Phi(\ten X),\Phi(\ten Y)\rangle=\sum_{I,K}S(I)S(K)\ten X_I\ten Y_K\mathbf 1\{H(I)=H(K)\}$,
where $I,K$ range over multi-indices. By Assumption~\ref{ass:hash} the collection $\{h_k\}$ is independent
of $\{s_k\}$, so sign and index expectations factor.

\begin{lemma}
\label{lem:collision}
If $I\ne K$ then $\Pr(H(I)=H(K))=1/m$.
\end{lemma}
\begin{proof}
Choose $k$ with $i_k\ne k_k$. By 2-wise independence and uniformity of $h_k$, $h_k(i_k)-h_k(k_k)\bmod m$
is uniform on $\{0,\ldots,m-1\}$, and it is independent of $\sum_{l\ne k}(h_l(i_l)-h_l(k_l))$. The sum of a
uniform residue and an independent residue is uniform.
\end{proof}

\begin{proof}[Proof of Theorem~\ref{thm:unbiased-tensor}]
$\E[S(I)S(K)]=\prod_k\E[s_k(i_k)s_k(k_k)]=\mathbf 1\{I=K\}$ by independence across modes and 2-wise
independence within modes. Hence $\E Z=\sum_I\ten X_I\ten Y_I=\langle\ten X,\ten Y\rangle$.
\end{proof}

\begin{proof}[Proof of Theorem~\ref{thm:variance}]
The deviation is $Z-\langle\ten X,\ten Y\rangle=\sum_{I\ne K}S(I)S(K)\ten X_I\ten Y_K\mathbf
1\{H(I)=H(K)\}$, so
\[
\E(Z-\langle\ten X,\ten Y\rangle)^2=\sum_{I\ne K}\sum_{I'\ne K'}\E[S(I)S(K)S(I')S(K')]\,
\E\big[\mathbf 1\{H(I)=H(K)\}\mathbf 1\{H(I')=H(K')\}\big]\,\ten X_I\ten Y_K\ten X_{I'}\ten Y_{K'} .
\]
\emph{Sign moments.} $\E[S(I)S(K)S(I')S(K')]=\prod_k\E[s_k(i_k)s_k(k_k)s_k(i_k')s_k(k_k')]$, and each factor
is $1$ if the four mode-$k$ indices can be matched in pairs and $0$ otherwise (Appendix~\ref{app:hash}). The
indices can be matched in pairs if and only if at least one of the pairings
$A_k:\{i_k=k_k,\ i_k'=k_k'\}$, $B_k:\{i_k=i_k',\ k_k=k_k'\}$, $C_k:\{i_k=k_k',\ k_k=i_k'\}$ holds. For a pattern
$\pi\in\{A,B,C\}^d$ say that $(I,K,I',K')$ is $\pi$-consistent if pairing $\pi_k$ holds in every mode $k$.
Then the sign moment is at most $\sum_\pi\mathbf 1\{(I,K,I',K')\text{ is }\pi\text{-consistent}\}$.

\emph{Index moments.} For $I\ne K$, the index expectation is at most $\Pr(H(I)=H(K))=1/m$ by
Lemma~\ref{lem:collision}.

\emph{Excluded pattern.} If $\pi=(A,\ldots,A)$, consistency forces $I=K$, which is excluded. Hence
\[
\E(Z-\langle\ten X,\ten Y\rangle)^2\le\frac1m\sum_{\pi\ne(A,\ldots,A)}T_\pi,\qquad
T_\pi=\sum_{\pi\text{-consistent}}|\ten X_I||\ten Y_K||\ten X_{I'}||\ten Y_{K'}|,
\]
where the constraints $I\ne K$, $I'\ne K'$ have been dropped, which only increases the right-hand side.

\emph{Bounding $T_\pi$.} Group the modes by the letter $\pi$ assigns them and write each multi-index as
$(\alpha,\beta,\gamma)$, its components in the $A$-, $B$- and $C$-modes; an empty group contributes a single
dummy index. Consistency means $I=(\alpha_1,\beta_1,\gamma_1)$, $K=(\alpha_1,\beta_2,\gamma_2)$,
$I'=(\alpha_2,\beta_1,\gamma_2)$, $K'=(\alpha_2,\beta_2,\gamma_1)$ for free indices
$\alpha_1,\alpha_2,\beta_1,\beta_2,\gamma_1,\gamma_2$. With $x=|\ten X|$ and $y=|\ten Y|$ entrywise, define
\[
U(\beta_1,\gamma_1;\beta_2,\gamma_2)=\sum_{\alpha}x_{\alpha\beta_1\gamma_1}y_{\alpha\beta_2\gamma_2},\qquad
V(\beta_1,\gamma_2;\beta_2,\gamma_1)=\sum_{\alpha}x_{\alpha\beta_1\gamma_2}y_{\alpha\beta_2\gamma_1}.
\]
Then $T_\pi=\sum_{\beta_1,\beta_2,\gamma_1,\gamma_2}U(\beta_1,\gamma_1;\beta_2,\gamma_2)
V(\beta_1,\gamma_2;\beta_2,\gamma_1)\le\|U\|_F\|V\|_F$ by the Cauchy--Schwarz inequality over the four free
indices, since relabelling arguments does not change a Frobenius norm. Viewing $x$ and $y$ as matrices
with rows indexed by $\alpha$, $U=x^\top y$ and $V=x^\top y$ up to a permutation of columns, so
$\|U\|_F,\|V\|_F\le\|x\|_F\|y\|_F=\|\ten X\|_F\|\ten Y\|_F$. Hence
$T_\pi\le\|\ten X\|_F^2\|\ten Y\|_F^2$, and there are $3^d-1$ patterns.
\end{proof}

\begin{proof}[Proof of Proposition~\ref{prop:representation}]
Fix one sketch $\Phi$. Its rows have disjoint supports, one per bucket, with entries $S(I)\in\{-1,1\}$, so
$\Phi\Phi^\top$ is diagonal with entries the bucket counts. Because $\Cov(\tilde{\mathbf x})=\sigma_x^2I$, the
population least-squares coefficient is $w=(\Phi\Phi^\top)^{+}\Phi b$, and $\beta=\Phi^\top w=\Pi b$ with
$\Pi$ the orthogonal projection onto the row space of $\Phi$. Coordinate-wise,
$(\Pi b)_I=S(I)\sum_{I':H(I')=H(I)}S(I')b_{I'}/c(I)$. The signs are independent of the index hashes and
$\E[S(I)S(I')]=\mathbf 1\{I=I'\}$ (proof of Theorem~\ref{thm:unbiased-tensor}), so
$\E(\Pi b)_I=b_I\kappa_I$. Since $\Pi$ is an orthogonal projection,
$\E\|\Pi b\|^2=\E\langle\Pi b,b\rangle=\sum_I\kappa_Ib_I^2$. For $B$ independent sketches,
$\E\|\bar\beta-b\|^2=\|\E\Pi b-b\|^2+B^{-1}\big(\E\|\Pi b\|^2-\|\E\Pi b\|^2\big)
=\sum_Ib_I^2(1-\kappa_I)^2+B^{-1}\sum_Ib_I^2(\kappa_I-\kappa_I^2)$, and the excess risk of a linear predictor
with coefficient $\bar\beta$ is $\sigma_x^2\|b-\bar\beta\|^2$. By Jensen's inequality
$\kappa_I\ge1/\E c(I)$, and $\E c(I)=1+(P'-1)/m$ by Lemma~\ref{lem:collision}. If the $P'$ coordinates are assigned to buckets
independently and uniformly, $c(I)-1\sim\mathrm{Binomial}(P'-1,1/m)$, and $\E[1/(1+N)]=(1-(1-q)^{N_0+1})/((N_0+1)q)$ for
$N\sim\mathrm{Binomial}(N_0,q)$ gives the closed form.
\end{proof}

\section{Proofs for Sections~\ref{sec:crosscov}--\ref{sec:pipeline}}
\label{app:proofs-cross}

\begin{proof}[Proof of Proposition~\ref{prop:cp-gram}]
For rank-one terms, the mode-$k$ unfolding of $\bigotimes_lu_l$ is $u_k(\bigotimes_{l\ne k}u_l)^\top$, and
\[
\Big\langle\bigotimes_{l\ne k}u_l,\bigotimes_{l\ne k}v_l\Big\rangle=\prod_{l\ne k}\langle u_l,v_l\rangle .
\]
Writing
$u_a^{(l)}$ for the rows of $\mat F_l$, $X_{i(k)}X_{i(k)}^\top=\sum_{a,b:i(a)=i(b)=i}u_a^{(k)}(u_b^{(k)})^\top(\mat
M_k)_{ab}$, and summing over $i$ gives the first term of \eqref{eq:sigma-cp}. With
$\bar{\ten X}=n^{-1}\sum_{a}\bigotimes_lu_a^{(l)}$, $n\bar X_{(k)}\bar X_{(k)}^\top=n^{-1}\mat F_k^\top\mat
M_k\mat F_k$, and $\sum_i\bar X_{i(k)}\bar X_{i(k)}^\top=\sum_iX_{i(k)}X_{i(k)}^\top-n\bar X_{(k)}\bar
X_{(k)}^\top$. For \eqref{eq:gram-cp}, $\sum_i\tilde y_i=0$ gives $\wh{\ten C}_{xy}=n^{-1}\sum_a\tilde
y_a\bigotimes_lu_a^{(l)}$, and mode products act factor-wise, so
$\ten B_{\mathrm{proxy}}=n^{-1}\sum_a\tilde y_a\bigotimes_lw_a^{(l)}$ with $w_a^{(l)}=\wh\Sigma_l^{-1}u_a^{(l)}$;
the same unfolding identity gives \eqref{eq:gram-cp}. The nonzero singular values and left singular vectors
of $B_{(k)}$ are the square roots of the eigenvalues and the eigenvectors of $B_{(k)}B_{(k)}^\top$. Costs:
the $2D$ Gram matrices cost $O((nR)^2\sum_kp_k)$; all $D$ leave-one-out Hadamard products cost
$O(D(nR)^2)$ with prefix and suffix products; each $\mat F_k^\top\mat M\mat F_k$ costs
$O((nR)^2p_k+nRp_k^2)$; whitening costs $O(nRp_k^2+p_k^3)$.
\end{proof}

\begin{proof}[Proof of Proposition~\ref{prop:sparse-semr}]
(a) The cross-covariance costs $O(nP)$ and the energies $O(P)$. On the retained sub-tensor, of size $\bar P$ per
observation, the mode covariances cost $O(n\bar P\bar p_k)$, the inverses $O(\bar p_k^3)$, and the mode
products and SVDs $O(\bar P\bar p_k)$ per mode. (b) Block-diagonality gives $\Sigma_k=\mathrm{diag}(\Sigma_k^{\star},\Sigma_k^{\circ})$
after reordering, so $\ten C_{xy}=\ten B\times_k\Sigma_k$ is supported on $\times_kJ_k^\star$; every slice
outside $J_k^\star$ has zero energy and every slice inside has positive energy, so the top $\bar p_k\ge|J_k^\star|$
coordinates include $J_k^\star$. The population covariance of the retained sub-tensor in mode $k$ is
proportional to $\Sigma_k[J_k,J_k]$, which is block-diagonal with block $\Sigma_k^\star$, so its inverse
acts on the $J_k^\star$ block by $(\Sigma_k^\star)^{-1}$ up to scale. The restricted proxy is therefore a
positive multiple of $\ten B$ restricted to $\times_kJ_k$, which is $\ten B$ padded with zeros; padding with
zero rows and columns does not change nonzero singular values, and a positive multiple does not change
normalized spectra.
\end{proof}

\begin{proof}[Proof of Proposition~\ref{prop:delta-limit}(c)]
Let $s_\ell>s_{\ell'}$, so $w_\ell>w_{\ell'}\ge0$ and $w_\ell>0$. The probability of an ordered draw
sequence $\sigma=(k_1,\ldots,k_{N_0})$ is $\prod_t\pi_t(\sigma)$, where $\pi_t(\sigma)=w_{k_t}/W_t$ with
$W_t=\sum_{j\in\mathcal A_{t-1}}w_j$ if $W_t>0$, and $\pi_t(\sigma)=1/|\mathcal A_{t-1}|$ otherwise. Let
$\sigma$ contain $\ell$, at position $t$, but not $\ell'$, and let $\sigma'$ be $\sigma$ with $\ell$ replaced
by $\ell'$; this is a bijection between the sequences that select $\ell$ but not $\ell'$ and those that
select $\ell'$ but not $\ell$. Before step $t$ both items remain, so the factors agree. At step $t$,
$W_t>0$ and $\pi_t(\sigma)=w_\ell/W_t\ge w_{\ell'}/W_t=\pi_t(\sigma')$. After step $t$ the remaining set of
$\sigma$ contains $\ell'$ and that of $\sigma'$ contains $\ell$, with the other items equal, so the
remaining weights are $W^{\sigma}_s=V_s+w_{\ell'}$ and $W^{\sigma'}_s=V_s+w_\ell>0$. If $W^\sigma_s>0$,
then $\pi_s(\sigma)=w_{k_s}/(V_s+w_{\ell'})\ge w_{k_s}/(V_s+w_\ell)=\pi_s(\sigma')$; if $W^\sigma_s=0$, then
$w_{k_s}=0$ and $\pi_s(\sigma)>0=\pi_s(\sigma')$. Hence $\Pr(\sigma)\ge\Pr(\sigma')$ and
\[
\Pr(\ell\text{ selected})-\Pr(\ell'\text{ selected})
=\sum_\sigma\big(\Pr(\sigma)-\Pr(\sigma')\big)\ge0 .
\]
If all scores are positive and $N_0<N$, the sequence that draws $\ell$ first and then $N_0-1$ items other
than $\ell'$ has positive probability and a strict inequality at step $1$, so the difference is positive.
\end{proof}

\begin{proof}[Proof of Proposition~\ref{prop:subset-id}]
Write $y=f+\varepsilon$ with $f=\sum_{r'\in S}\langle\ten W_{r'},\bigotimes_{k\in A^\star}x^{(k,r')}\rangle$.
Since $\varepsilon$ is independent of the factors and has finite mean, and the factors are independent with mean zero, $\E[\varepsilon\bigotimes_{k\in A}x^{(k,r)}]=\E[\varepsilon]\bigotimes_{k\in A}\E[x^{(k,r)}]=0$ and $\ten C^{(A,r)}=\E[f\bigotimes_{k\in A}x^{(k,r)}]$. Each term
of $f$ is a product of factors of component $r'$ over modes in $A^\star$. Take one term and
$\E\big[\prod_{k\in A^\star}\langle w,x^{(k,r')}\rangle\cdot\bigotimes_{k\in A}x^{(k,r)}\big]$, understood
coordinate-wise. If $r'\ne r$, or if $A\ne A^\star$, some factor appears exactly once in the product (a
mode of $A\triangle A^\star$ for component $r$, or any factor of component $r'\ne r$), and by independence
and zero mean the expectation vanishes. If $r'=r$ and $A=A^\star$, independence across modes gives
$\E[\langle\ten W_r,\bigotimes_kx^{(k,r)}\rangle\bigotimes_kx^{(k,r)}]=\ten W_r\times_{k\in A^\star}\Sigma_{k,r}$.
This proves (a) and (b); a mode product with nonsingular matrices is injective, so it is nonzero when
$\ten W_r\ne0$. For (c) take $A=\{k\}$ with $|A^\star|\ge2$ in (a). Part (d) follows by linearity in $f$.
\end{proof}

\begin{proof}[Proof of Proposition~\ref{prop:comp}]
(a) Under the model, $y$ is a function of $\varepsilon$ and of the factors of components in $S$, which are
independent of those of component $r\notin S$. Hence $\E[y\bigotimes_kx^{(k,r)}]=\E[y]\,\E[\bigotimes_k
x^{(k,r)}]=0$. (b) is Proposition~\ref{prop:subset-id}(b) with $A=\mathcal K$. (c) Under the global null,
with i.i.d.\ observations, for any fixed $\mathcal K$ and $\{\mathcal J_k^0\}$, $(y,\{\check{\mat X}^{(k,r)}\})$ has the same distribution as
$(y^{\pi},\{\check{\mat X}^{(k,r)}\})$ for any fixed permutation $\pi$, so the observed maximum $T_0$ and the
permuted maxima $T_1,\ldots,T_L$ are exchangeable. The event $T_0>\hat t$ requires $T_0$ to exceed at least
$\lceil(1-\alpha_c)L\rceil$ of the $T_\ell$, which has probability at most
$(L+1-\lceil(1-\alpha_c)L\rceil)/(L+1)\le\alpha_c+1/(L+1)$.
\end{proof}

\section{Caching the Coordinate Scores}
\label{app:caching}
The dCor coordinate scores $\wh\tau_{k,j}^{(r)}$ do not depend on the sampled modes, so three strategies give
identical selections. \emph{Cache-all} scores every mode once, in $O(Rn\log n\sum_{k=1}^Dp_k)$ time.
\emph{Recompute} scores only the sampled modes in each repetition, in $O(Rn\log n\sum_b\sum_{k\in\mathcal
K^{(b)}}p_k)$ time, which is cheaper than cache-all when $BD_0\ll D$. \emph{Lazy} caching scores a mode the
first time it is sampled and stores the result, at cost $O(Rn\log n\sum_{k\in\mathcal K^\cup}p_k)$ with
$\mathcal K^\cup=\bigcup_b\mathcal K^{(b)}$; since $|\mathcal K^\cup|\le\min(D,BD_0)$ this never exceeds either
alternative, but it is random. The reference implementation uses cache-all for the dCor scores and lazy
caching for the CCE scores and component screens, which depend on the sampled mode set.

\end{document}